\documentclass[10pt,letterpaper,journal]{IEEEtran}

\usepackage{cite}
\usepackage{amsmath,amssymb}
\usepackage{graphicx}
\usepackage{url}
\usepackage{tcad-visuals}

\title{Budgeted Decomposition Search for Care-Aware Multi-Output Window Resynthesis}
\author{Ruofei~Tang, Lei~Chen, Mingxuan~Yuan,~\IEEEmembership{Member,~IEEE,}\\
        Martin~Wong,~\IEEEmembership{Fellow,~IEEE,}
        and Jianliang~Xu,~\IEEEmembership{Fellow,~IEEE}%
\thanks{Ruofei Tang, Lei Chen, and Mingxuan Yuan are with Huawei Noah's Ark Lab, Hong Kong SAR, China (e-mail: \{tang.ruofei1, lc.leichen, yuan.mingxuan\}@huawei.com).}%
\thanks{Martin Wong and Jianliang Xu are with the Department of Computer Science, Hong Kong Baptist University, Hong Kong SAR, China (e-mail: \{mdfwong, xujl\}@comp.hkbu.edu.hk).}}

\begin{document}
\maketitle
\raggedbottom

\begin{abstract}
Conventional logic optimization relies on fast small-window transformations that saturate quickly, leaving broader multi-output sharing and contextual don't-cares unexploited.
General multi-output Boolean decomposition can extract compact shared subfunctions under don't-cares, yet scaling it to full circuits under bounded runtime is challenging: large networks admit vast numbers of overlapping windows, while each window spans a large space of recursive decompositions whose final circuit sizes must be compared through actual synthesis.
We present a budgeted, care-aware multi-output window resynthesis framework for AND-inverter graphs (AIGs) that controls cost through two decoupled decisions.
At the circuit level, the workflow directs effort through sample-first, multi-wave selection of low-overlap variable-arity windows across distinct logic regions, extracts sound controllability and one-hop per-output observability don't-cares via bounded analysis, and applies conflict-free replacements in batch.
Inside each window, our window resynthesis engine combines bitplane beam search and rescue coloring with pre-synthesis subtree pruning on a shared planning graph, concentrating a dynamic-stopping evaluation budget on retained decompositions and leading realizations.
Across 46 EPFL and IWLS 2005 benchmarks under a 300-s budget after strong AIG optimization saturates (where AIG-only baselines stall below 0.3\%), our framework reduces AND count by 4.76\% on 1 CPU (5.59\% ASAP7 area) and 6.11\% on 64 CPUs (6.29\% ASAP7 area at $+$1.73\% mean delay change), and still removes 1.50\% of ANDs and 2.24\% of area after 600~s of deep hybrid synthesis.
Inside the engine, bitplane split search accelerates serial decomposition by 11.28$\times$, while subtree pruning speeds single-window search by 4.48$\times$ over matched-budget unpruned evaluation (increasing saved ANDs from 424 to 499) and by 12.68$\times$ over an unpruned 2,048-plan reference while retaining 92.8\% of its savings.
\end{abstract}

\begin{IEEEkeywords}
Logic synthesis, AND-inverter graph (AIG), Boolean decomposition, multi-output resynthesis, don't-care optimization, budgeted search.
\end{IEEEkeywords}

\section{Introduction}
\label{sec:introduction}

Combinational logic optimization reduces circuit complexity before technology mapping, with AND-inverter graphs (AIGs) serving as the standard representation in modern synthesis flows~\cite{brayton2010abc}.
Low-effort local passes such as rewriting~\cite{mishchenko2006dag}, refactoring, and resubstitution~\cite{lee2022simulation} achieve high throughput on small regions, yet saturate once immediate local redundancies are exhausted.
At the opposite extreme, SAT- and QBF-based exact synthesis and solver-driven subcircuit minimization push past local optima~\cite{haaswijk2020exact,reichl2023qbf,reichl2024eslim}, but per-subcircuit formal solving limits coverage of large networks under tight time budgets.
Between these extremes lies a clear need for \emph{medium-effort} optimization that harvests broader structural headroom under tunable runtime budgets.

Restructuring larger multi-output regions jointly under contextual don't-cares offers a natural path to this regime~\cite{mishchenko2005cdc}.
Recent multi-output and concurrent passes~\cite{riener2022window,zhu2023mffw,tang2025mffw,chen2025rewiring,tempiacalvino2026shared} rely on precomputed libraries, local resubstitution, or bounded sweeps rather than recursive functional decomposition over wide cones.
Early KL-cut methods applied decomposition with small windows and simple divisor heuristics~\cite{martinello2010klcuts,machado2017decomposition}, while EDGE showed that recursive Boolean decomposition can synthesize compact circuits at high search cost~\cite{tangEDGEDBMSEmpoweredBoolean2025}.

Our subsequent work on compatible-vector clustering lowered the cost of individual care-aware multi-output decomposition steps~\cite{tangMultiOutputBooleanDecomposition2026}.
Scaling decomposition to full circuits under bounded runtime still requires deciding which windows to resynthesize and which decompositions to realize.
At the \emph{circuit level}, large AIGs admit too many variable-width windows to enumerate, reconvergence hinders greedy growth, unbounded SAT care extraction stalls on deep fanin cones, and overlapping replacements conflict.
At the \emph{window level}, each window spans a vast space of recursive decompositions, parity structures, and realizations whose intermediate widths correlate imperfectly with final AIG size, bounding how many complete candidates each call can synthesize.

This paper presents a budgeted, care-aware multi-output AIG resynthesis framework with two decoupled layers.
The outer circuit layer directs resynthesis calls across waves to low-overlap variable-arity windows, extracts sound bounded-cone controllability and one-hop per-output observability don't-cares, and splices compatible replacements in batch.
Inside each window, our window resynthesis engine builds on EDGE and our efficient Boolean decomposition engine, combining bitplane bound/free split search and shared-DAG subtree pruning with dynamic-stopping plan evaluation, parity co-synthesis, and care-aware refinements.
Our main contributions are:
\begin{itemize}
\item \textbf{Circuit-Level Resynthesis:} A sample-first, multi-wave pass that constructs variable-arity fanout-free windows via calibrated widening with rollback, MUX-aware and shared-support cone growth, and joint expansion, derives bounded-TFI controllability and one-hop per-output observability don't-cares, and applies positive- and zero-gain replacements under role-based conflict, cycle, and optional level-guard checks.
\item \textbf{Window Resynthesis Engine:} A budgeted engine coupling bitplane beam search and rescue coloring with active-support shared-DAG subtree pruning, dual cofactor encoding, dynamic-stopping three-lane plan evaluation, affine parity co-synthesis, bitplane care simplification, and a two-level recovery funnel.
\item \textbf{Full-Circuit Evaluation:} Across 46 EPFL and IWLS 2005 benchmarks in 300~s after strong AIG optimization saturates (where AIG-only baselines stall below 0.3\%), our framework cuts AND count by 4.76\% on 1 CPU (5.59\% ASAP7 area) and 6.11\% on 64 CPUs (6.29\% ASAP7 area at $+$1.73\% delay vs.\ $+$7.27\% for 1-CPU \textit{DeepSyn}, and 4.55\% fewer 6-LUTs); after 600~s of \textit{DeepSyn}, it improves 41/46 circuits, averaging 1.20\% AND and 1.68\% area reduction on 1 CPU and 1.50\% AND and 2.24\% area reduction on 64 CPUs (vs.\ 0.41\% area for a 64-CPU \textit{DeepSyn} portfolio).
\item \textbf{Ablation and Scaling Analysis:} Across 600 frozen windows and all 46 circuits, bitplane split search accelerates serial search over 2D matrix clustering by 13.52$\times$ (15.38$\times$ with First-Fit abort and 11.28$\times$ with rescue coloring, for a 4.68$\times$ window speedup), while subtree pruning speeds window search by 4.48$\times$ over matched-budget unpruned $K=256$ (raising saved ANDs from 424 to 499) and by 12.68$\times$ over an unpruned 2,048-plan reference at 92.8\% savings retention.
\end{itemize}

Section~\ref{sec:background} reviews background, Sections~\ref{sec:large_window_resynthesis} and~\ref{sec:single_window_optimization} detail the circuit-level workflow and window resynthesis engine, Section~\ref{sec:experimental_results} presents experimental results, and Section~\ref{sec:conclusion} concludes.

\section{Background}\label{sec:background}

\subsection{Boolean Functions and Logic Networks}\label{subsec:background_functions_networks}
\textbf{Boolean Function.} Let $\mathbb{B} = \{0, 1\}$ and let $X = \langle x_1, \dots, x_n\rangle$ be $n$ ordered input variables with underlying variable set $\{x_1, \dots, x_n\}$ (also denoted $X$ when unambiguous). An $n$-input, $m$-output Boolean function $F: \mathbb{B}^n \to \mathbb{B}^m$ has components $F = \langle f_1, \dots, f_m\rangle$, specified by a truth table over all $2^n$ assignments $x \in \mathbb{B}^n$.

\textbf{Don't-Cares.} A don't-care (DC) leaves an output unconstrained under a given input assignment during synthesis~\cite{mishchenko2005cdc,mishchenko2006flexibilities}, arising from unreachable local inputs (controllability DCs, or CDCs) or downstream masking of output differences (observability DCs, or ODCs). We model an incompletely specified function as $\langle F, \mathcal{C}\rangle$ with per-output care sets $\mathcal{C} = \langle C_1, \dots, C_m\rangle$, where $C_j \subseteq \mathbb{B}^n$ and $C = \bigcup_{j=1}^m C_j$ is the union care set: a valid implementation $F' = \langle f'_1, \dots, f'_m\rangle$ must satisfy $f'_j(x) = f_j(x)$ for all $x \in C_j$ and $j \in \{1, \dots, m\}$, reducing to a shared care set when every $C_j = C$.

\textbf{AND-Inverter Graph.} An AND-inverter graph (AIG) is a directed acyclic combinational network from primary inputs (PIs) to primary outputs (POs) whose internal nodes are two-input AND gates and whose edges may carry inverters~\cite{brayton2010abc}. Its AND-node count (AND count) serves as the technology-independent area proxy, while logic depth is the maximum number of AND gates along any directed PI-to-PO path.

\subsection{Multi-Output Boolean Decomposition}\label{subsec:background_decomposition}
\textbf{Serial Decomposition.} Following classical Ashenhurst-Curtis decomposition (ACD)~\cite{curtis1962switching}, serial decomposition for $\langle F, \mathcal{C}\rangle$ over $X$ selects a bound set $X_b \subseteq X$ and a free set $X_f \subseteq X$ with $X_b \cup X_f = X$ and shared variables $X_s = X_b \cap X_f$~\cite{tangMultiOutputBooleanDecomposition2026}. The bound/free split is disjoint when $X_s = \emptyset$, as in classical disjunctive decomposition~\cite{bertacco1997disjunctive}, and joint when $X_s \neq \emptyset$. With $x_b$ and $x_f$ denoting the assignments of $x$ on $X_b$ and $X_f$, serial decomposition realizes $F$ on $\mathcal{C}$ as
\begin{equation}\label{eq:bg_serial_decomp}
f_j(x) = H_j(G(x_b), x_f), \quad \forall x \in C_j,\; j \in \{1, \dots, m\},
\end{equation}
where the bound function $G$ produces $k$ intermediate bits and the reconstruction function $H = \langle H_1, \dots, H_m\rangle$ combines them with $x_f$ to recover the $m$ outputs.

\textbf{States and Encoding.} Under a fixed bound/free split, each bound assignment $x_b \in \mathbb{B}^{|X_b|}$ induces a vector indexed by the free assignments $x_f \in \mathbb{B}^{|X_f|}$. When $x_b$ and $x_f$ agree on $X_s$, output coordinate $j$ at $x_f$ stores $f_j(x) \in \mathbb{B}$ if $x \in C_j$ and wildcard $\ast$ otherwise, while assignments disagreeing on $X_s$ take $\ast$ on all outputs. Two vectors conflict if some free assignment and output $j$ specify opposite concrete bits, and a set of vectors is compatible when no pair conflicts. Partitioning nonempty bound-assignment vectors into $q$ compatible groups (independently within each $X_s$-assignment block when $X_s \neq \emptyset$, so $q$ is the maximum block state count and all-wildcard rows remain unconstrained) corresponds to $q$-coloring this row conflict graph and defines $q$ intermediate states~\cite{wan1992decomposition,tangMultiOutputBooleanDecomposition2026}. Constructing $G$ and $H$ separates compatible-state grouping from injective binary encoding: assigning each state a distinct $k$-bit code of width $k \ge \lceil \log_2 q \rceil$ defines $G(x_b)$ and constrains $H$ on the concrete entries merged into each state. Because both the compatible grouping and the binary code assignment shape $G$ and $H$ in recursive synthesis, $q$ and $k$ measure only the intermediate interface~\cite{tangMultiOutputBooleanDecomposition2026}.

\textbf{Parallel Decomposition.} Parallel decomposition partitions the output functions into disjoint groups, each retaining the corresponding per-output care sets over its active inputs. Applying serial and parallel decomposition recursively forms a decomposition graph~\cite{tangEDGEDBMSEmpoweredBoolean2025}.

Existing decomposition methods differ in function representation, care handling, and target structure. Classical decomposition charts identify intermediate states from distinct bound-assignment patterns of fully specified functions~\cite{curtis1962switching}, while cube-cover methods merge compatible patterns for incompletely specified multi-output functions~\cite{wan1992decomposition}, and binary decision diagram (BDD) methods extract shared subfunctions across single or multiple outputs on symbolic graphs~\cite{wurth1995multiple,lai1996obdd}. Other formulations use Boolean satisfiability (SAT) and interpolation to check Ashenhurst or bi-decomposability on larger functions~\cite{lin2008ashenhurst,lee2008bidecomp}, apply truth-table ACD to single-output delay-driven look-up table (LUT) mapping~\cite{tempiacalvino2025acd}, or decompose functions through two-input bi-decomposition operators~\cite{mishchenko2001bidecomposition}.

\subsection{Local Logic Optimization}\label{subsec:background_local_opt}
\begin{figure*}[t]
\centering
\includegraphics{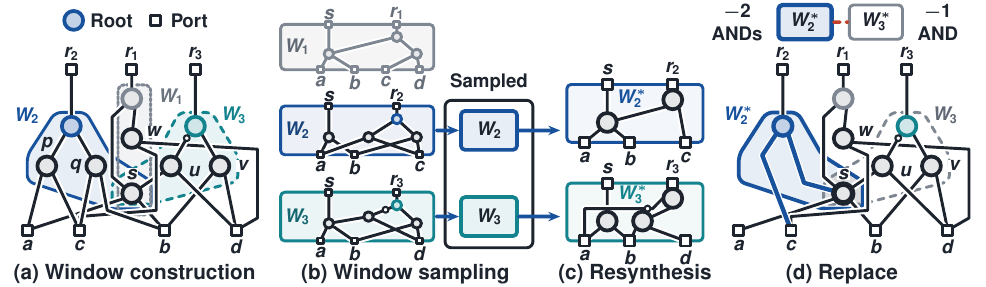}
\caption{Circuit-level resynthesis workflow on a reduced-arity illustrative AIG ($3$--$4$ window inputs). Hollow bubbles mark inverted edges. (a)~Window construction yields candidate windows $W_1$, $W_2$, and $W_3$, which overlap at node $s$. (b)~Window sampling selects $W_2$ and $W_3$. (c)~Each sampled window $W_i$ is resynthesized into an implementation $W_i^*$ with the same boundary ports. (d)~$W_2$ and $W_3$ share $s$ (shaded), so only $W_2^*$, which saves two ANDs, is applied; $W_3^*$, which saves one, is not.}
\label{fig:workflow-overview}
\end{figure*}
Peephole logic optimization iteratively selects a local region, resynthesizes its function, and applies a functionality-preserving replacement when it improves cost~\cite{lee2023peephole}; parallel formulations evaluate many local candidates concurrently and resolve structural overlaps on a conflict graph to apply compatible replacements in batch~\cite{liu2023rethinking,sun2024parallel}. A cut of a root node is a set of leaves that intercepts every path from the PIs to the root, expressing the root as a single-output function of its leaves for heuristic or exact DAG-aware cut rewriting~\cite{mishchenko2006dag,riener2019onthefly,riener2020exact,haaswijk2020exact,yang2012lazyman}. Extending the boundary to multiple outputs defines an input interface supplying signals to the subgraph and an output interface collecting all internal signals with external fanout, so multiple roots and their shared logic form a single replacement unit. Among such regions, KL-cuts bound both input and output counts for factored-form divisor extraction~\cite{martinello2010klcuts,machado2017decomposition}, while reconvergence-driven windowing constructs input-bounded multi-output subgraphs around reconvergent paths~\cite{riener2022window}.

\textbf{Fanout-Free Windows.} A fanout-free window (FFW) $W=\langle I,N,O\rangle$ extends the region enclosed by a root cut to multiple outputs: the cut leaves supply the ordered inputs $I$ ($I\cap N=\emptyset$), $N$ denotes the internal AND nodes, $O\subseteq N$ collects the ordered internal nodes with fanout outside $N$, and every nonconstant fanin of a node in $N$ lies in $I\cup N$~\cite{zhu2023mffw,tang2025mffw}. For a fixed $I$, a maximum fanout-free window (MFFW) cannot be expanded without adding inputs~\cite{zhu2023mffw,tang2025mffw}, while recent concurrent and multiple-node optimization frameworks resynthesize multiple sites or MFFWs within a larger divisor and DC analysis window~\cite{chen2025rewiring,tempiacalvino2026shared}.

\subsection{Motivation and Challenges}\label{subsec:background_motivation}
Our framework builds on two prior foundations by the authors: EDGE~\cite{tangEDGEDBMSEmpoweredBoolean2025}, which introduced recursive serial and parallel decomposition with search-range caps and root-circuit evaluation for standalone functions, and our efficient Boolean decomposition engine~\cite{tangMultiOutputBooleanDecomposition2026}, which formulated wildcard-aware compatible-vector grouping and state-encoding refinement. Turning these standalone primitives into a practical, repeated circuit-optimization pass under explicit budgets poses two open challenges:
\begin{itemize}
\item \textbf{Circuit-Level Selection and Soundness:} Large AIGs admit vast numbers of overlapping variable-arity FFWs ($n \in [6, 16]$, $m \le 30$). Exhaustive root enrichment dominates pass runtime on large graphs, unbounded SAT care analysis stalls on deep cones, and simultaneous replacements that independently exploit local ODCs can invalidate one another's masking assumptions unless protected by conflict and acyclicity rules (Section~\ref{sec:large_window_resynthesis}).
\item \textbf{Pre-Synthesis Filtering and Budgeted Search:} Repeated window calls cannot afford per-split 2D matrix construction or unpruned recursive expansion. Because interface metrics $q,k$ correlate imperfectly with composed AIG size, the engine must score packed bitplanes incrementally with bounded conflict-coloring rescue, prune uncompetitive branches on a shared planning DAG using active-support child-table evidence \emph{before} recursive expansion, and steer a dynamic-stopping evaluation budget across retained plans (Section~\ref{sec:single_window_optimization}).
\end{itemize}

\section{Circuit-Level Resynthesis}\label{sec:large_window_resynthesis}

\subsection{Overview}\label{subsec:lwr_overview_contract}
Fig.~\ref{fig:workflow-overview} illustrates one wave of our circuit-level workflow, which prepares windows for the resynthesis engine (Section~\ref{sec:single_window_optimization}) and splices accepted implementations back into the AIG. Given an initial per-pass call budget $B$ (fixed by default, or scaled by $\lfloor(|A|+48{,}000)/64{,}000\rfloor$ on large graphs under adaptive budgeting), a pass executes up to four waves with wave budget $B_w \le B$ so that overlap or validity rejections do not waste call capacity. Within each wave, step~(a) samples roots across circuit depth up to a per-wave root limit and constructs variable-arity candidate windows (Section~\ref{subsec:lwr_window_collection}). Sample-first pool enrichment and coverage-aware sampling in step~(b) select low-overlap windows across distinct regions (Section~\ref{subsec:lwr_screening_sampling}), which a pre-synthesis wave filter partitions into a node-disjoint primary set and a bounded soft-overlap secondary set (at most two windows per internal node) before upstream and one-hop fanout analysis derives each admitted window's care constraints (Section~\ref{subsec:lwr_care_extraction}).

In step~(c), each admitted window $W=\langle I,N,O\rangle$ with $n=|I|\in[n_{\min},n_{\max}]$ (default $[6,16]$) and $m=|O|\le m_{\max}=30$ reaches the resynthesis engine as $\langle F,\mathcal{C},A_0\rangle$: its $n$-input, $m$-output function $F=\langle f_1,\dots,f_m\rangle$, its per-output care sets $\mathcal{C}=\langle C_1,\dots,C_m\rangle$, and its original window AIG $A_0$, which supplies the AND-count baseline and reusable output cones. The engine composes candidate AIGs $A^*$ (shown as $W_i^*$ in Fig.~\ref{fig:workflow-overview}) and requires
\begin{equation}\label{eq:lwr_window_contract}
A^*_j(x) = f_j(x), \quad \forall x \in C_j,\; j \in \{1, \dots, m\}.
\end{equation}
By default, only verified candidates that strictly reduce the window AND count enter replacement. Accepted candidates from the secondary set may still share internal nodes or masked boundary signals, as $W_2$ and $W_3$ share $s$ in Fig.~\ref{fig:workflow-overview}. Step~(d) selects a compatible, acyclic subset with high total local AND saving and splices its implementations together (Section~\ref{subsec:lwr_replacement_splice}). Remaining call budget (capped by deferred or rejected candidates) rolls into the next wave on the updated AIG with a mixed seed, skipping tried window identifiers if a wave leaves the circuit unchanged.

\subsection{Window Construction}\label{subsec:lwr_window_collection}
We construct FFWs $W=\langle I,N,O\rangle$ that remain independently replaceable: $I\cap N=\emptyset$, every node in $N$ draws its nonconstant fanins from $I\cup N$, and no output in $O=\tcadfunctionfont{Boundary}(N)$ may reach an input in $I$ outside $N$, preventing combinational cycles upon individual replacement. $\tcadfunctionfont{GeometryValid}(I,N)$ verifies disjointness, fanin closure, and absence of external $O$-to-$I$ paths.

\subsubsection{Seed and Widening}\label{subsubsec:lwr_seed_construction}
Internal ANDs are partitioned into $16$ equal-width logic-level bands and drawn via priority-adjusted round-robin sampling up to the wave root limit. From a root $r$, backward expansion starts at $I=\{r\}$ and repeatedly moves the highest-level AND node $u\in I$ whose expansion keeps $|I|\le n_{\text{base}}=\min(n_{\max},\max(12,n_{\min}))$ into $N$, replacing $u$ in $I$ with its nonconstant fanins outside $I\cup N$ and closing $|I|=n_{\text{base}}$ with size-preserving ($\Delta_I\le 0$) expansions. The root is rejected if $|I|<n_{\min}$.

When $|I|=n_{\text{base}}<n_{\max}$, calibrated widening explores a trajectory of one-input ($\Delta_I=+1$) leaf expansions followed by $\Delta_I\le 0$ closure and a transient fanout preview (requiring raw gain $\ge 3$ and preview outputs $\le 20$) up to $n_{\max}$, retaining the highest-scoring improving prefix under internal-node gain minus convex truth-table growth ($0,3,7,12,18$) and excess-output ($>10$) penalties. If downstream growth of a widened cut later hits external $O$-to-$I$ reentry or exceeds $m_{\max}$, construction rolls back to the saved $n_{\text{base}}$-leaf seed rather than discarding the root. Focused wide-window passes set $n_{\min}=13$ and $n_{\max}=16$.

\subsubsection{Window Expansion}\label{subsubsec:lwr_node_expansion}
Algorithm~\ref{alg:lwr_window_expansion} details the two fixed-input growth operators. \tcadfunctionfont{NodeExpand} absorbs supported fanout consumers $\tcadfunctionfont{Consumers}(O)$ under an eligibility policy $\eta$ requiring either both fanins in $N$ (base policy) or one fanin in $N$ and the other in $I\cup N$ (refinement policy). For each eligible consumer $v$, \tcadfunctionfont{RankStep} evaluates output-count delta $\Delta_O$ (admitting moves keeping $|O'|\le m_{\max}$ or strictly reducing $|O|$ on recoverable intermediate cuts), detects two-branch MUX wedges $\mathit{mux}(v)\in\{2,1,0\}$, orders feasible moves by $\langle\Delta_O,-\mathit{mux},\mathit{lev},\mathrm{id}\rangle$, and pairs a MUX leg with its apex as an atomic unit $U$ whenever joint absorption stays within $m_{\max}$.

\begin{algorithm}[t]
\caption{Fixed-input window expansion}\label{alg:lwr_window_expansion}
\footnotesize
\SetKwFunction{FMain}{NodeExpand}
\Fn{\FMain{$W$, $\eta$, $m_{\max}$}}{
  \KwIn{Window $W=\langle I,N,O\rangle$, policy $\eta$, output cap $m_{\max}$}
  \KwOut{Window with input set $I$, or reject}
  $O\gets\FuncSty{Boundary}(N)$\;
  \lIf{$O=\emptyset$ or not $\FuncSty{GeometryValid}(I,N)$}{\KwRet reject}
  \While{true}{
    $\mathcal{E}\gets\{v\in\FuncSty{Consumers}(O)\setminus(I\cup N):\eta(v)\}$\;
    $\mathcal{S}\gets\{\FuncSty{RankStep}(v,W,\eta,m_{\max}):v\in\mathcal{E}\text{ feasible}\}$\;
    \lIf{$\mathcal{S}=\emptyset$}{\Break}
    $\langle U,\Delta_O,\mathit{mux},\mathit{lev},\mathrm{id}\rangle\gets\operatorname*{arg\,min}_{\mathcal{S}}\langle\Delta_O,-\mathit{mux},\mathit{lev},\mathrm{id}\rangle$\;
    $N\gets N\cup U$;\quad $O\gets\FuncSty{Boundary}(N)$\;
  }
  \KwRet $\langle I,N,O\rangle$ if $1\le|O|\le m_{\max}$ and $\FuncSty{GeometryValid}(I,N)$, else reject\;
}
\BlankLine
\SetKwFunction{FMain}{ConeExpand}
\Fn{\FMain{$W$, $m_{\max}$}}{
  \KwIn{Window $W=\langle I,N,O\rangle$ and output cap $m_{\max}$}
  \KwOut{Window with input set $I$ and bounded output growth}
  $n_0\gets|N|$;\quad $o_0\gets|O|$\;
  \For{each round, up to a round limit}{
    $\mathcal{B}\gets\emptyset$\;
    \ForEach{$a\in\FuncSty{Anchors}(I\cup O)$}{
      $D\gets\FuncSty{CollectCone}(a,I,N)$\;
      \lIf{$D$ fails or is empty}{\Continue}
      $N'\gets N\cup D$;\quad $O'\gets\FuncSty{Boundary}(N')$\;
      \If{$\FuncSty{GeometryValid}(I,N')$ and $1\le|O'|\le m_{\max}$ and $|D|\ge 4(|O'|-|O|)$ and $|N'|-n_0\ge 4(|O'|-o_0)$}{
        $\mathcal{B}\gets\mathcal{B}\cup\{N'\}$\;
      }
    }
    \lIf{$\mathcal{B}=\emptyset$}{\Break}
    $N\gets\operatorname*{arg\,max}_{N'\in\mathcal{B}}\langle|N'|-2\max(0,|\FuncSty{Boundary}(N')|-o_0),|N'|\rangle$\;
    $O\gets\FuncSty{Boundary}(N)$\;
  }
  \KwRet $\langle I,N,O\rangle$\;
}
\end{algorithm}

\tcadfunctionfont{ConeExpand} absorbs reconvergent and shared-support bundles atomically across up to eight rounds. Seeding bounded fanout anchors $\tcadfunctionfont{Anchors}(I\cup O)$ from both $O$ and $I$ reaches both downstream reconvergence above $O$ and sibling cones sharing only boundary inputs $I$. $\tcadfunctionfont{CollectCone}(a,I,N)$ gathers missing fanins back to $I\cup N$ up to $96$ ANDs, permitting $|O'|\le m_{\max}$ to grow provided every added output brings at least four internal ANDs incrementally and relative to $\langle n_0,o_0\rangle$. Roots are scanned in batches, deduplicating geometries and stopping once trial $B$-window coverage plateaus for four batches.

\subsection{Pool Enrichment and Sampling}\label{subsec:lwr_screening_sampling}
\subsubsection{Sample-First Enrichment}\label{subsubsec:lwr_candidate_evaluation}
To avoid enriching every valid root on large AIGs, when valid seed windows exceed $\max(24,4B_w)$, level-banded coverage sampling first trims the seed pool to a shortlist $P$ of at most $\max(24,4B_w)$ low-overlap seeds, and enrichment expands only $P$. First, single-step sidetracks from each seed's cut trace generate same-root alternatives $A$; the cut maximizing $\phi_s(W)=-\alpha(W)$, where $\alpha(W)$ counts ancestor-related input pairs in $I$, joins $P$ if it beats the seed, after which \tcadfunctionfont{NodeExpand} refines $P$ and $A$.

Second, for each refined $W\in P$, \tcadfunctionfont{ConeExpand} expands $W$ and up to eight cuts in $A$ (largest-area, highest-$\phi_s$, and six stably hashed cuts). On packed 64-bit truth bitplanes, the functional proxy $\phi_f(W)=\langle\kappa_{\max}(W),\rho(W)\rangle$ inspects two- and three-input blocks $Z$ of effective inputs, measuring bit compression $\kappa(Z)=|Z|-\lceil\log_2 r(Z)\rceil$ from distinct joint output cofactors $r(Z)$ ($\rho(W)$ being the fraction of blocks with $\kappa(Z)>0$); any pair with $r\le 2$ witnesses $\kappa_{\max}=2$ and skips three-input supersets, adding the top-$\phi_f$ companion to $P$.

Third, when $|I|<n_{\max}$, a three-hop search around $I\cup O$ selects the adjacent cone maximizing added internal ANDs minus $3d$ for $d\le\min(4,n_{\max}-|I|)$ extra inputs, closes it via $\Delta_I\le 0$ expansion, \tcadfunctionfont{NodeExpand}, and \tcadfunctionfont{ConeExpand}, and admits multi-output joint windows ($2\le|O|\le 8$) before deduplicating $P$.

\subsubsection{Coverage-Aware Sampling}\label{subsubsec:lwr_coverage_sampling}
In mixed-arity passes ($n_{\min}<13$), candidates with $n>12$ must satisfy node-density thresholds ($|N|\ge 4n$ for $n\ge 14$), and windows with $n>13$ are capped to $\max(1,\lfloor B_w/12\rfloor)$ slots while smaller candidates remain. \tcadfunctionfont{NextByCoverage}$(P\setminus S,S)$ then greedily selects candidates with the smallest fraction of internal nodes already covered by $S$ (breaking ties by more uncovered internal nodes) until remaining candidates are fully covered.

\subsection{Window Care-Set Extraction}\label{subsec:lwr_care_extraction}
For each admitted window, 512-lane SIMD simulation across the upstream transitive fanin (TFI) marks observed leaf assignments as reachable. If $|\text{TFI}|>200{,}000$, SAT queries are skipped and unobserved rows remain conservatively retained; if $2{,}048<|\text{TFI}|\le 200{,}000$, breadth-first traversal truncates the cone at a $2{,}048$-AND local cut with free cut inputs. Bounded SAT ($2{,}000$-conflict shared cap, optionally conjoined with a window-wide external masking clause) tests remaining patterns: unsatisfiable assumption conflict clauses project onto excluded cubes that remain globally sound under the relaxed cut (verified disjoint from observed rows), while satisfiable models clear clause-free cubes via local simulation and bit-flipping without certifying global PI reachability from local-cut models. Pruning aliased-leaf contradictions yields a shared mask $C_{\text{sh}}\subseteq\mathbb{B}^n$.

Second, if an output $o_j\in O$ fans out externally only to AND gates whose side inputs precede $o_j$ topologically and lie outside $N$, $o_j$ is unobservable whenever all such side inputs evaluate to $0$~\cite{mishchenko2006flexibilities}. Testing private activation literals on each masked output's side-input disjunction ($256$ conflicts, $128$ queries) prunes proved-unobservable cubes from $C_{\text{sh}}$ to form $C_j\subseteq C_{\text{sh}}$ (satisfying $O_j(u)=1 \Rightarrow x(u)\in C_j$ for every global PI vector $u$), with union care $C=\bigcup_{j=1}^m C_j\subseteq C_{\text{sh}}$.

\subsection{Window Replacement}\label{subsec:lwr_replacement_splice}
\begin{figure}[t]
\centering
\includegraphics{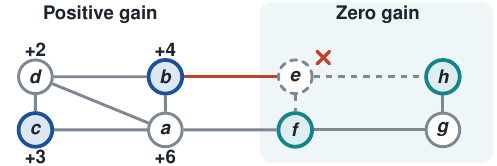}
\caption{Edges mark replacement conflicts and node labels give local AND savings. Selecting $\{b,c\}$ ($7$ saved ANDs vs.\ $6$ for $a$) blocks zero-gain $e$; Pass~2 then adds $\{f,h\}$.}
\label{fig:replacement-conflicts}
\end{figure}

Simultaneous replacement prevents structural overlap and invalidation of another window's one-hop ODC mask via a role-based conflict graph assigning incident nodes roles among \emph{internal}, \emph{hidden} (non-output internal), \emph{protected} (one-hop masked output), \emph{leaf}, and \emph{observation} (masking side input), connecting candidates that share internal nodes, pair hidden with leaf, or pair protected with leaf or observation~\cite{riener2019onthefly,liu2023rethinking}. Per connected component (Fig.~\ref{fig:replacement-conflicts}), Pass~1 selects a high-gain independent set over positive-gain candidates via multi-start degree-weighted greedy construction refined by one- and two-vertex exchanges; when zero-gain mode is enabled, equal-AND candidates ($n\le 12, m\le 8$) with distinct canonical structure enter Pass~2 with unit weights on the residual conflict-free subgraph.

Three-color depth-first search from POs checks combined structural dependencies and iteratively evicts the lowest-gain candidate on any cycle. Optionally, a slack-aware level guard supplies leaf-arrival and external-fanout required bounds during window resynthesis and checks a flattened post-selection timing graph to evict candidates causing shared-slack violations. Evictions release non-rejected conflict neighbors and refill the compatible set. Internal/leaf disjointness, protection of pre-topological masking literals, global acyclicity, and per-output care equivalence~\eqref{eq:lwr_window_contract} ensure by topological induction from PIs to POs that simultaneous splicing preserves circuit functionality.

\section{Window Resynthesis Engine}\label{sec:single_window_optimization}
\begin{figure*}[t]
\centering
\includegraphics{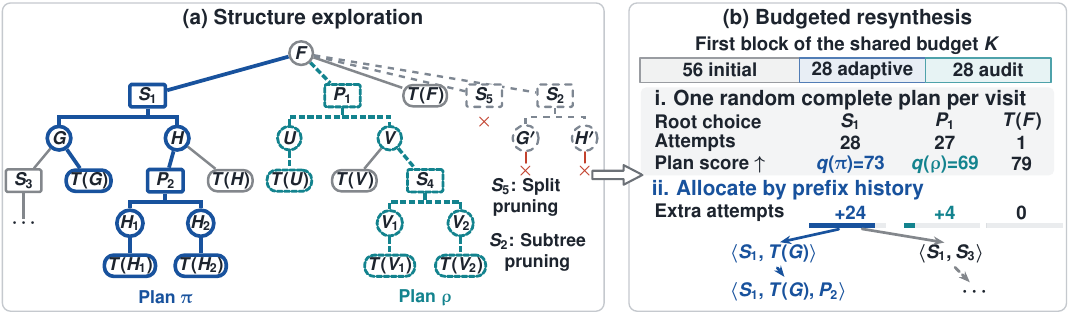}
\input{figures/engine-workflow/caption.tex}
\label{fig:engine-workflow}
\end{figure*}

\subsection{Overview}\label{subsec:swo_problem_hierarchy}

Given $\langle F,\mathcal{C},A_0\rangle$ (and optional arrival/required bounds under the level guard), our window resynthesis engine searches for a care-equivalent AIG $A^*$ satisfying~\eqref{eq:lwr_window_contract} that reduces $|A_0|$ within a bounded budget. Building on EDGE's recursive framework~\cite{tangEDGEDBMSEmpoweredBoolean2025} and our efficient Boolean decomposition engine~\cite{tangMultiOutputBooleanDecomposition2026}, it prunes uncompetitive decompositions at two pre-synthesis stages before composing terminal subfunctions (Fig.~\ref{fig:engine-workflow}(a)). First, bitplane bound/free split search halts high-state serial splits during incremental beam expansion and rescues borderline low-width splits via conflict coloring ($S_5$). Second, subtree pruning ranks serial and active-support parallel choices on a memoized planning DAG and withholds recursion from lower-ranked choices ($S_2$, leaving $G'$ and $H'$ unexpanded). Selecting one retained action at every reached subproblem occurrence, including direct synthesis where supported, defines a complete \emph{plan} ($\pi$ or $\rho$) in $\Pi$.

Because $|\Pi|$ can still exceed the synthesis budget, the engine evaluates plans in blocks across initial, adaptive, and audit lanes sharing a duplicate-suppression cache and dynamic stopping gates (Fig.~\ref{fig:engine-workflow}(b)). Two structural paths wrap this core search. When $\mathcal{C}$ differs across outputs, the engine searches under $C=\bigcup_j C_j$ to preserve cross-output sharing, simplifies under $\mathcal{C}$, and runs a per-output pass only if at least three ANDs remain and $\mathcal{C}$ drops support or prunes at least $1/16$ of $C$ (retaining the shared winner on ties). Gaussian elimination over each $C_j$ extracts affine parity outputs into shared XOR trees, strips them to resynthesize non-affine residuals when headroom remains, and folds parity-symmetric inputs into $x_i\oplus x_j$. Care-aware refinements and a recovery funnel finalize leading candidates before full-table verification.

\subsection{Bitplane Split Search}\label{subsec:swo_serial_early_rejection}

Constructing two-dimensional bound-by-free matrices across split enumerations becomes expensive as window arity grows to $n\le 16$~\cite{tangEDGEDBMSEmpoweredBoolean2025}. Our engine instead stores $\langle F,\mathcal{C}\rangle$ as packed 64-bit bitplanes (one care plane plus $m$ output planes under shared care, or dual on-care and off-care planes per output under per-output care) and explores disjoint bound sets layer by layer for $b=|X_b|\in\{1,\dots,n-1\}$ via beam search (retaining all generated bound sets for $n\le 7$ and the $24$ lowest-state bound sets per size for $n\ge 8$). Extending a parent bound set transposes a single input axis in place using SIMD bit-permutation masks, placing all $2^{n-b}$ free assignments of each bound row into contiguous slices without materializing a matrix.

For a split with $b\ge 2$ bound inputs and $|X_s|$ shared variables, $H$ has $|X_H|=n-b+|X_s|+k$ inputs (shrinking below $n$ when $k<b-|X_s|$, i.e., $q\le 2^{b-1}$ for disjoint splits), requiring $b\le 15$ and $|X_H|\le 15$. The First-Fit abort limit $L$ is $0$ before the beam fills, $\max(q_{\text{beam}},2^{b-1})$ once the beam is full before the per-size shortlist fills, and $\max(q_{\text{beam}},2^{k_{\text{worst}}})$ once both are full; streaming bitwise conflict checks across common care words (hash-accelerated on fully specified slices with at least seven private bound bits) abort once opened states exceed $L>0$.

Whenever First-Fit over partial rows ($b\le 8$) lands within a small slack of $T\in\{2^{k-1},L\}$ ($2\le T\le 16$), the scorer runs \emph{rescue coloring}: active rows are sorted by descending care density and repacked greedily; if still above $T$, it tests exact bipartiteness for $T=2$ (up to $64$ rows) via linear bitplane sweeps or runs bounded DSATUR backtracking ($24$-backtrack cap, seeded by a clique lower bound) for $3\le T\le 16$ (up to $32$ rows). Shortlisted disjoint splits per size are finally refined with up to two shared variables to supply joint bound/free splits.

\subsection{Subtree Pruning}\label{subsec:swo_subtree_pruning_planspace}

At each subproblem $\Phi=\langle F,\mathcal{C}\rangle$, shortlisted serial splits compete against parallel output partitions on a memoized shared planning DAG (Algorithm~\ref{alg:swo_pruned_tree}) keyed by $\Phi$ and $\tcadfunctionfont{StepCounts}(p)$. Direct synthesis attaches whenever $\Phi$ lies within the terminal limit ($n\le 15$, or $n=16$ after compatibility-checked support reduction), and expansion stops at $n\le 4$ or depth three (raised to four after two serial steps on wide non-compact subproblems).

\begin{algorithm}[t]
\caption{Pruned planning DAG construction}\label{alg:swo_pruned_tree}
\footnotesize
\SetKwFunction{BuildTree}{BuildNode}
\Fn{\BuildTree{$\Phi,p,\mathcal{M}$}}{
  \KwIn{Function $\Phi=\langle F,\mathcal{C}\rangle$, path $p$, shared node table $\mathcal{M}$}
  \KwOut{Retained planning DAG node rooted at $\Phi$}
  $\mathit{key}\gets\langle\Phi,\FuncSty{StepCounts}(p)\rangle$\;
  \lIf{$\mathit{key}\in\mathcal{M}$}{\KwRet $\mathcal{M}[\mathit{key}]$}
  $v\gets$ new node for $\Phi$;\quad $\mathcal{M}[\mathit{key}]\gets v$\;
  \lIf{direct synthesis supports $\Phi$}{add termination to $v$}
  \lIf{depth or small-input limit reached}{\KwRet $v$}
  \BlankLine
  $D\gets\FuncSty{Choices}(\Phi,p)\cup\FuncSty{CofactorAlts}(\Phi,p)$\;
  \ForEach{$a\in D$}{
    $U_a\gets\FuncSty{ChildTables}(\Phi,a)$;\quad $r_a\gets\FuncSty{Evidence}(U_a)$\;
  }
  sort $D$ by $r_a$, ties in canonical order\;
  \BlankLine
  $R\gets\emptyset$\;
  \ForEach{$k\in\{\text{serial},\text{parallel}\}$}{
    $a\gets\FuncSty{FirstOfKind}(D,k)$;\quad \lIf{$a\neq\bot$}{$R\gets R\cup\{a\}$}
  }
  \ForEach{$a\in D$ in rank order}{
    \lIf{$|R|\ge Q(\Phi,p)$}{\Break}
    $R\gets R\cup\{a\}$\;
  }
  \BlankLine
  \ForEach{$a\in R$ in rank order}{
    $w\gets$ new choice $a$\;
    \ForEach{$\Psi\in U_a$ in child order}{
      $t\gets{}$\BuildTree{$\Psi,p\mathbin{\|}a,\mathcal{M}$}\;
      $\FuncSty{AddChild}(w,t)$\;
    }
    $\FuncSty{AddChoice}(v,w)$\;
  }
  \KwRet $v$\;
}
\end{algorithm}

On non-compact windows, $\tcadfunctionfont{CofactorAlts}$ assigns hypercube state codes placing similar $H$-cofactors at small Hamming distance to the top two first-occurrence serial splits ($3\le q\le 16$, $|X_H|\ge 6$) so alternate $G,H$ pairs compete on child evidence $r_a$. Parallel candidates combine two- and three-way pattern groupings with swap-refined active-support bipartitions (up to three per node). For each choice $a\in D$ with child tuple $U_a$, $\tcadfunctionfont{Evidence}(U_a)$ estimates active dimensions via SIMD derivative masks across care pairs, ordering choices by fewer input-output dependencies, fewer care-restricted transitions, smaller peak estimated active input count, smaller table footprint $\sum m_c 2^{n_c}$, and smaller input imbalance (verifying row compatibility before dropping inputs in synthesis). Root quota $Q_0(n,m)=\min(10,5+\lfloor\max(n-3,0)/2\rfloor+\mathbf{1}[m\ge 3])$ tightens to $6$ at depth $1$, $4$ at depth $2$ ($n\ge 9$, non-compact), and $3$ otherwise, with $\tcadfunctionfont{FirstOfKind}$ reserving each available operator family before pruning ($S_2$ in Fig.~\ref{fig:engine-workflow}(a)).

\subsection{Budgeted Evaluation}\label{subsec:swo_sampling_realization}

Exact multi-word completion counts $N(v)=\mathbf{1}_{\text{term}(v)}+\sum_{a\in R(v)}\prod_{u\in\text{children}(a)}N(u)$ allow \tcadfunctionfont{DrawUntried} to sample untried complete plans extending any decision prefix by index without enumerating $\Pi$. \tcadfunctionfont{Realize} synthesizes terminal subfunctions into variants $V$, a three-step synthesis probe builds $V'=\{\tcadfunctionfont{Probe}(A):A\in V\}$, and $c(\pi)=\min_{A\in V\cup V'}|A|$ sets score $q(\pi)=|A_0|-c(\pi)$ in history $\mathcal{H}$.

\begin{algorithm}[t]
\caption{Budgeted plan evaluation}\label{alg:swo_plan_sampling}
\footnotesize
\SetKwFunction{SamplePlans}{SamplePlans}
\SetKwFunction{SelectPrefix}{SelectPrefix}
\SetKwFunction{EvaluatePlan}{Evaluate}
\Fn{\SamplePlans{$T,A_0,K$}}{
  \KwIn{Retained DAG $T$, original AIG $A_0$, cap $K$ (default $256$)}
  \KwOut{Successful records of history $\mathcal{H}$}
  $\mathcal{H}\gets\emptyset$;\quad $P_0\gets$ root choices of $T$;\quad $P\gets P_0$\;
  $\rho_I,\rho_U\gets$ independent rotations over $P_0$;\quad $B_{\text{blk}}\gets\min(K,112)$\;
  \While{$|\mathcal{H}|<K$ and an untried plan remains}{
    $\langle n_I,n_A,n_U\rangle\gets\FuncSty{Allocate}(\min(B_{\text{blk}},K-|\mathcal{H}|))$\;
    \ForEach{$b\in\FuncSty{RoundRobin}(\rho_I,\mathcal{H},n_I)$}{
      \EvaluatePlan{$T,A_0,b$, initial, $\mathcal{H}$}\;
      \lIf{$\FuncSty{Hopeless}(P_0,\mathcal{H},A_0)$}{\KwRet $\mathcal{H}^+$}
    }
    \While{$n_A>0$ and $P$ has an available prefix}{
      $\langle x,P\rangle\gets{}$\SelectPrefix{$P,\mathcal{H}$}\;
      \EvaluatePlan{$T,A_0,x$, adaptive, $\mathcal{H}$};\quad $n_A\gets n_A-1$\;
      \lIf{$\FuncSty{Hopeless}(P_0,\mathcal{H},A_0)$}{\KwRet $\mathcal{H}^+$}
    }
    \ForEach{$b\in\FuncSty{RoundRobin}(\rho_U,\mathcal{H},n_U+n_A)$}{
      \EvaluatePlan{$T,A_0,b$, audit, $\mathcal{H}$}\;
      \lIf{$\FuncSty{Hopeless}(P_0,\mathcal{H},A_0)$}{\KwRet $\mathcal{H}^+$}
    }
    \If{$\FuncSty{Hopeless}(P_0,\mathcal{H},A_0)$ or $\FuncSty{Stagnant}(\mathcal{H})$ or not $\FuncSty{Uncertain}(P_0,\mathcal{H})$}{\Break}
    $B_{\text{blk}}\gets 48$\;
  }
  \KwRet $\mathcal{H}^+$ (successful records of $\mathcal{H}$)\;
}
\BlankLine
\Fn{\SelectPrefix{$P,\mathcal{H}$}}{
  $x\gets\FuncSty{BestPrefix}(P,\mathcal{H})$\;
  \If{$\FuncSty{Ready}(x,\mathcal{H}_x)$}{
    $P\gets(P\setminus\{x\})\cup\FuncSty{Extend}(x)$;\quad $x\gets\FuncSty{BestPrefix}(P,\mathcal{H})$\;
  }
  \KwRet $\langle x,P\rangle$\;
}
\BlankLine
\Fn{\EvaluatePlan{$T,A_0,x,\ell,\mathcal{H}$}}{
  $\pi\gets\FuncSty{DrawUntried}(T,x,\mathcal{H})$;\quad $V\gets\FuncSty{Realize}(\pi)$\;
  \lIf{$V=\emptyset$}{add $\langle\pi,\ell,\text{failure}\rangle$ to $\mathcal{H}$; \KwRet}
  $V'\gets\{\FuncSty{Probe}(A):A\in V\}$;\quad $q(\pi)\gets|A_0|-\min_{A\in V\cup V'}|A|$\;
  add $\langle\pi,\ell,V,V',q(\pi)\rangle$ to $\mathcal{H}$\;
}
\end{algorithm}

Algorithm~\ref{alg:swo_plan_sampling} starts with a $112$-plan block split $56/28/28$ across initial, adaptive, and audit lanes (Fig.~\ref{fig:engine-workflow}(b)) and continues in $48$-plan blocks ($24/12/12$) up to $K=256$. With $a_x$ attempts, $f_x$ failures, $s_x$ valid samples, and uniform-lane interquartile spread $D\ge 1$, \tcadfunctionfont{BestPrefix} minimizes $I(x)=\overline{c}_{\text{best half}}(x)+D(f_x/a_x)-2D/\lfloor\sqrt{s_x}\rfloor$ for $s_x>0$ (using an optimistic prior before the first valid score) and expands $x$ via \tcadfunctionfont{Extend} once $a_x\ge 4\max(1,|x|)$ and $s_x\ge 2$. Once a valid incumbent exists, \tcadfunctionfont{Hopeless} aborts at $80$ evaluations and block boundaries if every unexhausted root has $\ge 4$ attempts (roots without valid scores remain unresolved until exhausted) and $c_{\text{best}}>|A_0|+\max(10,\lfloor|A_0|/3\rfloor)$; at block boundaries ($112,160,208$), \tcadfunctionfont{Stagnant} stops after $96$ non-improving evaluations, and \tcadfunctionfont{Uncertain} stops once competitive unexhausted roots have $\ge 7$ attempts ($\ge 4$ when trailing by $>\max(8,2D)$) and lane winners share a root choice or differ by at most $\max(1,D)$ ANDs.

\subsection{Implementation Design Space}\label{subsec:swo_implementation_choices}

When $c_{\text{best}}\le c_{\text{ref}}+\max(10,\lfloor c_{\text{ref}}/4\rfloor)$ for $c_{\text{ref}}=\min(|A_0|,c_{\text{best}})$, post-sampling stages refine up to four distinct finalists, re-ranking after each stage.
\textbf{Terminal Realization} supplements fast proxy-selected DC completions (plus a memoized $n\le 11$ care-aware ISOP alternative on incomplete serial children) with BDD-free bipolar per-output care ISOP covers and shared SOP divisor extraction.
\textbf{State Encoding and Output-Cone Reuse} explore alternative minimum-width state codes across $16$ exact or local-search trials and select per output between $A_0$ and the candidate under structural hashing.
\textbf{Care-Masked Simplification} simulates all $2^n$ patterns on compact candidates ($\le 160$ ANDs, tightened to $\le 96$ for $n\ge 14$), propagates exact reconvergent observability from $\mathcal{C}$, and applies up to eight commits of constant/literal merging and two-divisor MFFC resubstitution.

\subsection{Recovery Funnel}\label{subsec:swo_recovery_funnel}

The refined finalists enter a two-level AIG recovery funnel using sliced balancing, rewriting, refactoring, and resubstitution passes: \emph{short recovery} optimizes up to four distinct finalists from their probed checkpoints, and \emph{long continuation} extends the leader (plus a structurally distinct runner-up within two ANDs of $|A_0|$ in zero-gain mode), followed by care-masked simplification. Checkpoint recovery at $112$ and $208$ sampled plans similarly optimizes near-incumbent probed circuits without perturbing bandit scores, and a gated non-finalist slot optimizes $A_0$ (winning only on strict AND reduction), followed by optional level-guard checks and full-table care verification~\eqref{eq:lwr_window_contract}.

\section{Experimental Results}
\label{sec:experimental_results}

\subsection{Experimental Setup}
\label{subsec:exp_setup}

\begin{table*}[t]
\centering
\caption{Full-Circuit Resynthesis Comparison Under a 300-s Wall-Clock Budget (Seed 97).}
\label{tab:main_f}
\tcadtableformat
\sisetup{mode=match,reset-text-series=false,retain-explicit-plus=true,table-align-text-before=false}
\setlength{\tabcolsep}{0pt}
\begin{tabular*}{\textwidth}{@{\extracolsep{\fill}} l c S[table-format=+2.2] S[table-format=+2.1] c S[table-format=+2.2] S[table-format=+2.2] S[table-format=+1.2] S[table-format=+1.2] S[table-format=+1.2] @{}}
\toprule
& & \multicolumn{4}{c}{AIG Change (vs.\ Frozen Start)} & \multicolumn{2}{c}{ASAP7} & \multicolumn{2}{c}{6-LUT} \\
\cmidrule(lr){3-6}\cmidrule(lr){7-8}\cmidrule(l){9-10}
Method & CPUs & {AND (\%)} & {Med.} & Matched W/T/L & {$\Delta$Lev} & {Area (\%)} & {Delay (\%)} & {LUT (\%)} & {Lev (\%)} \\
\midrule
\multicolumn{10}{@{}l}{\textit{(a) After one Strong-ABC pass}} \\
\addlinespace[1.2pt]
Conventional & 1 & -0.24 & -2.0 & 42/4/0 & {\hphantom{0}\underline{\num{-0.74}}} & -0.92 & {\underline{\num{+0.61}}} & -0.36 & {\underline{\num{+0.27}}} \\
Strong-ABC & 1 & -1.67 & -18.5 & 36/5/5 & \bfseries -3.59 & -1.00 & \bfseries -1.73 & -0.93 & \bfseries -0.98 \\
DeepSyn & 1 & \bfseries -10.50 & {\underline{\num{-70.0}}} & 13/4/29 & +42.11 & \bfseries -11.11 & +3.40 & \bfseries -7.77 & +4.58 \\
\tcadrowtint{\textwidth}\textbf{Ours} & 1 & -5.28 & -45.0 & -- & +1.15 & -6.00 & +2.51 & -3.68 & +3.45 \\
Partition & 64 & -0.70 & -6.5 & 41/4/1 & -0.33 & -1.22 & +1.21 & -0.63 & +0.53 \\
\tcadrowtint{\textwidth}\textbf{Ours} & 64 & {\hphantom{0}\underline{\num{-6.75}}} & \bfseries -75.0 & -- & {\hphantom{0}\underline{\num{-0.74}}} & {\hphantom{0}\underline{\num{-7.13}}} & +1.55 & {\underline{\num{-4.63}}} & +0.99 \\
\midrule
\multicolumn{10}{@{}l}{\textit{(b) After Strong-ABC first saturation}} \\
\addlinespace[1.2pt]
Conventional & 1 & -0.04 & 0.0 & 42/4/0 & -0.13 & -0.12 & {\underline{\num{+0.40}}} & -0.18 & {\underline{\num{+0.72}}} \\
Strong-ABC & 1 & -0.18 & -0.5 & 42/4/0 & {\hphantom{0}\underline{\num{-0.54}}} & +0.24 & \bfseries +0.13 & +0.01 & \bfseries +0.47 \\
DeepSyn & 1 & \bfseries -9.79 & {\underline{\num{-61.5}}} & 13/4/29 & +45.46 & \bfseries -11.45 & +7.27 & \bfseries -8.06 & +6.83 \\
\tcadrowtint{\textwidth}\textbf{Ours} & 1 & -4.76 & -41.0 & -- & +0.37 & -5.59 & +2.78 & -3.45 & +3.50 \\
Partition & 64 & -0.28 & -3.0 & 41/4/1 & +0.22 & +0.05 & +1.13 & -0.39 & {\underline{\num{+0.72}}} \\
\tcadrowtint{\textwidth}\textbf{Ours} & 64 & {\hphantom{0}\underline{\num{-6.11}}} & \bfseries -73.5 & -- & \bfseries -0.61 & {\hphantom{0}\underline{\num{-6.29}}} & +1.73 & {\underline{\num{-4.55}}} & +2.20 \\
\bottomrule
\end{tabular*}
\par\vspace{3pt}\noindent
\parbox{\textwidth}{\footnotesize AND (\%), Area (\%), Delay (\%), LUT (\%), and Lev (\%) report equal-weighted means of per-circuit percentage changes across all 46 circuits; Med.\ reports median AND node change. Matched W/T/L reports paired AND wins/ties/losses of \textbf{Ours} at the same CPU count (1-CPU \textbf{Ours} vs.\ 1-CPU baselines; 64-CPU \textbf{Ours} vs.\ 64-CPU baselines). Bold marks best and underline marks second best per regime and column.}
\end{table*}

\textbf{Implementation and Benchmarks.}
Our framework is implemented in C++ inside ABC~\cite{brayton2010abc} over variable window sizes $n \in [6, 16]$ and $m \le 30$; unless noted otherwise, each pass explores up to 8,192 roots, samples up to 128 windows, and evaluates up to $K = 256$ plans per window with dynamic stopping.
We evaluate on 46 combinational benchmarks: all 20 circuits from the EPFL suite~\cite{amaru2015epfl} (10 arithmetic and 10 random/control) together with 26 combinational AIGs derived from IWLS 2005 OpenCores and Gaisler RTL designs~\cite{albrecht2005iwls} (retaining \texttt{leon3} and omitting duplicate-scale \texttt{leon3mp}; same-name EPFL and IWLS \texttt{i2c} and \texttt{mem\_ctrl} are distinct circuits of 901 vs.\ 801 and 31,104 vs.\ 6,786 first-saturation ANDs).

\textbf{Starting Regimes and Baselines.}
Using a strong four-step standard AIG sequence (\textit{Strong-ABC}, combining \texttt{resyn3}, \texttt{\&dc2}, \texttt{drwsat2}, and \texttt{compress2rs}), we construct three frozen starting points per benchmark:
\begin{enumerate}
\item \textit{After one Strong-ABC pass} (Table~\ref{tab:main_f}(a)): one Strong-ABC pass (76 to 797,287 ANDs, median 5,853), testing resynthesis after routine pre-optimization.
\item \textit{After Strong-ABC first saturation} (Table~\ref{tab:main_f}(b) and Sections~\ref{subsec:exp_engine}--\ref{subsec:exp_framework}): repeating Strong-ABC until the first zero-gain cycle (removing 261.9 further ANDs on average; 13/46 already unchanged), testing headroom once standard local passes saturate.
\item \textit{Post-DeepSyn} (Table~\ref{tab:main_b}): running 600-s \texttt{\&deepsyn} (seed 97) in ABC~\cite{brayton2010abc}, testing remaining headroom after heavy hybrid synthesis.
\end{enumerate}
From each frozen start, all methods run under a 300-s wall-clock budget (seed 97 in Table~\ref{tab:main_f}; seed 11 in Table~\ref{tab:main_b}): \textit{Conventional} (repeated \texttt{compress2rs}, 1 CPU), \textit{Strong-ABC} (continuing the four-step sequence, 1 CPU), \textit{DeepSyn} (1-CPU \texttt{\&deepsyn}, plus a 64-CPU parallel \texttt{\&deepsyn} portfolio in Table~\ref{tab:main_b}), \textit{Partition} (64-CPU \texttt{\&stochsyn} interleaving per-partition and global \texttt{compress2rs}), and \textit{Ours} (an eight-step cycle alternating positive-gain-only and zero-gain-enabled window resynthesis passes with \texttt{compress2rs}, run at both 1 CPU for equal-resource parity and 64 CPUs for parallel throughput).

\textbf{Environment, Verification, and Mapping.}
Experiments run on Linux hosts with AMD EPYC 9965 processors under a 16-GiB memory limit (64-CPU runs on exclusive hosts; 1-CPU runs pinned to dedicated physical cores).
Over 300~s, 1-CPU \textit{Ours} uses 299 median CPU-s, while 64-CPU \textit{Ours} uses 1,218, 1,102, and 1,358 median CPU-s across the three regimes (versus 19,196 median CPU-s for the 64-CPU \textit{DeepSyn} portfolio) due to sequential \texttt{compress2rs} and inter-wave steps.
Checkpoints at 60, 120, 180, 240, and 300~s record the best completed AIG, and every output AIG passed ABC \texttt{cec} against the original benchmark.
Metrics report signed changes ($\Delta$, negative denoting reduction or lower delay) relative to the frozen start.
Start and 300-s AIGs are mapped directly without structural choices (\texttt{\&dch})~\cite{chatterjee2006bias} or post-mapping resynthesis (\texttt{\&mfs}) to the 47-gate 7-nm ASAP7 library~\cite{clark2016asap7} via priority-cut mapping (\texttt{\&nf}, balanced in tables and area-oriented noted in text)~\cite{mishchenko2007priority} and to 6-LUTs via delay-oriented \texttt{\&if}~\cite{mishchenko2007lut,mishchenko2007priority}.

\subsection{Full-Circuit Comparison}
\label{subsec:exp_fullcircuit}

\begin{figure*}[t]
\centering
\includegraphics{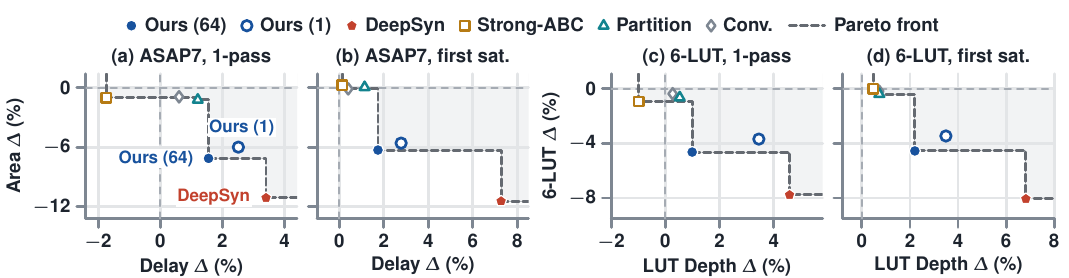}
\caption{Post-mapping tradeoffs across 46 circuits under a 300-s budget (seed 97). Each point reports mean percentage change from the frozen start; lower-left is better, and shading marks the region dominated by the discrete Pareto front.}
\label{fig:fullcircuit-comparison}
\end{figure*}

\textbf{Resynthesis After Standard AIG Flows.}
Table~\ref{tab:main_f} shows that \textit{Ours} continues shrinking circuits well past the point where AIG-only flows stall, even under 1-CPU parity.
After one Strong-ABC pass, the three AIG-only baselines reduce AND count by at most 1.67\%, while 1-CPU \textit{Ours} achieves 5.28\% (median $-$45.0 ANDs, winning 42/46 over \textit{Conventional} with zero losses and 36/46 with 5 losses over \textit{Strong-ABC}) and 64-CPU \textit{Ours} reaches 6.75\% (1.46\% pooled across total nodes), lowers mean depth ($\Delta\mathrm{Lev} = -0.74$), and attains the largest median reduction ($-$75.0 vs.\ $-$70.0 for \textit{DeepSyn}).
Once Strong-ABC reaches first saturation, all AIG-only baselines stall below 0.3\% (0.04\%--0.28\%).
At 1-CPU parity, \textit{Ours} reduces AND count by 4.76\% (0.66\% pooled, median $-$41.0, winning 42/46 with zero losses against both 1-CPU AIG baselines and beating 1-CPU \textit{DeepSyn} on 13/46); scaling to 64 CPUs reaches 6.11\% (1.14\% pooled, removing 31,842 of 2,805,308 total ANDs, median $-$73.5 vs.\ $-$61.5 for \textit{DeepSyn}, improving over 1-CPU \textit{Ours} on 35/46 circuits with zero losses and beating \textit{DeepSyn} on 15/46).
Excluding the top three absolute contributors (EPFL \texttt{mem\_ctrl}, \texttt{arbiter}, and \texttt{des\_perf}), 64-CPU \textit{Ours} retains 3.71\% (3.17\% on 1 CPU) after first saturation versus at most 0.24\% for the AIG-only baselines (4.11\% and 3.56\% vs.\ at most 1.08\% after one pass).

Across benchmark families after first saturation, 64-CPU \textit{Ours} averages $-$9.78\% ANDs and $-$9.96\% ASAP7 area ($-$1.14\% delay, $\Delta\mathrm{Lev}=-3.50$) on the 20 EPFL circuits ($-$18.89\% on random/control and $-$0.68\% on arithmetic, where \textit{DeepSyn} averages $-$1.25\% ANDs at $+$210.5 levels) and $-$3.28\% ANDs and $-$3.47\% area ($+$3.94\% delay, $\Delta\mathrm{Lev}=+1.62$) on the 26 IWLS circuits.
While \textit{Ours} reduces mean depth overall ($\Delta\mathrm{Lev} = -0.61$ vs.\ $+$45.46 for \textit{DeepSyn}), unconstrained area optimization permits depth increases on 26/46 circuits and balanced ASAP7 delay increases on 28/46 circuits when the optional level guard is disabled.

\textbf{Post-Mapping Pareto Tradeoff.}
In Table~\ref{tab:main_f} and Fig.~\ref{fig:fullcircuit-comparison}(a)--(d), AIG-only baselines stall near zero area change after first saturation ($-$0.12\% to $+$0.24\%), while 1-CPU \textit{Ours} cuts balanced ASAP7 area by 6.00\% and 5.59\% ($+$2.51\% and $+$2.78\% delay; 4.56\% and 4.24\% area-oriented) and 64-CPU \textit{Ours} cuts area by 7.13\% and 6.29\% (5.64\% and 5.38\% area-oriented) at $+$1.55\% and $+$1.73\% delay (versus $+$3.40\% and $+$7.27\% for \textit{DeepSyn}).
Thus 64-CPU \textit{Ours} sits on the discrete Pareto front across all four panels (as 1-CPU \textit{Ours} does among 1-CPU methods): after first saturation, moving from \textit{Strong-ABC} to 64-CPU \textit{Ours} cuts area by 6.53 percentage points for 1.61 percentage points of delay, while moving to \textit{DeepSyn} gains 5.16 area points at a 5.54 delay-point penalty (leaving 64-CPU \textit{Ours} faster on 21/46 circuits).
On 6-LUT mapping, \textit{Ours} cuts LUT count by 3.68\% and 3.45\% on 1 CPU and by 4.63\% and 4.55\% on 64 CPUs ($+$0.99\% and $+$2.20\% LUT depth vs.\ $+$4.58\% and $+$6.83\% for \textit{DeepSyn}).

\begin{table}[t]
\centering
\caption{Selected Circuits After Strong-ABC First Saturation.}
\label{tab:case_studies}
\tcadtableformat
\sisetup{mode=match,reset-text-series=false,retain-explicit-plus=true,table-align-text-before=false}
\setlength{\tabcolsep}{0pt}
\begin{tabular*}{\columnwidth}{@{\extracolsep{\fill}} l S[table-format=+2.1] S[table-format=+2.1] S[table-format=+2.1] S[table-format=+2.1] S[table-format=+2.1] S[table-format=+3.1] @{}}
\toprule
& \multicolumn{2}{c}{AND (\%)} & \multicolumn{2}{c}{Area (\%)} & \multicolumn{2}{c}{Delay (\%)} \\
\cmidrule(lr){2-3}\cmidrule(lr){4-5}\cmidrule(l){6-7}
Circuit & {Ours} & {DeepSyn} & {Ours} & {DeepSyn} & {Ours} & {DeepSyn} \\
\midrule
\multicolumn{7}{@{}l}{\textit{Multi-output AND wins}} \\
\addlinespace[1.0pt]
\texttt{bar} & \bfseries -2.6 & 0.0 & \bfseries -14.2 & 0.0 & +8.8 & \bfseries 0.0 \\
\texttt{des\_perf} & \bfseries -10.5 & -1.1 & \bfseries -13.6 & -2.6 & +23.6 & \bfseries +5.1 \\
\texttt{systemcdes} & \bfseries -11.1 & -2.5 & \bfseries -22.9 & -14.8 & +5.1 & \bfseries -3.9 \\
\addlinespace[3.5pt]
\multicolumn{7}{@{}l}{\textit{Delay tradeoffs}} \\
\addlinespace[1.0pt]
\texttt{i2c}\raisebox{0.45ex}{\fontsize{6}{6}\selectfont\dag} & -13.2 & \bfseries -24.2 & -9.7 & \bfseries -24.1 & \bfseries -2.3 & +60.2 \\
\texttt{priority} & -5.4 & \bfseries -12.9 & -3.5 & \bfseries -8.0 & \bfseries +6.7 & +60.5 \\
\texttt{max} & -0.5 & \bfseries -4.6 & \bfseries +2.6 & +9.8 & \bfseries -2.2 & +132.0 \\
\addlinespace[3.5pt]
\multicolumn{7}{@{}l}{\textit{Adverse mapped-area case}} \\
\addlinespace[1.0pt]
\texttt{des\_area} & \bfseries -3.4 & -0.4 & +14.8 & \bfseries -10.3 & +5.0 & \bfseries +1.1 \\
\bottomrule
\end{tabular*}
\par\vspace{3pt}\noindent
\parbox{\columnwidth}{\footnotesize Compares 64-CPU \textbf{Ours} against 1-CPU \textit{DeepSyn} under balanced ASAP7 mapping; bold marks the better value. \raisebox{0.45ex}{\fontsize{6}{6}\selectfont\dag}EPFL \texttt{i2c} (901 starting ANDs); \texttt{bar}, \texttt{priority}, and \texttt{max} are from EPFL, and \texttt{des\_perf}, \texttt{systemcdes}, and \texttt{des\_area} are from IWLS 2005.}
\end{table}

\textbf{Per-Circuit Analysis.}
Table~\ref{tab:case_studies} compares 64-CPU \textit{Ours} and \textit{DeepSyn} on seven representative benchmarks after first saturation.
On multi-output datapaths, \textit{DeepSyn} stalls at 0.0\% on \texttt{bar} (2,952 ANDs) while \textit{Ours} removes 2.6\% of ANDs and cuts ASAP7 area by 14.2\% ($+$8.8\% delay), and on \texttt{des\_perf} (60,544 ANDs) and \texttt{systemcdes} (2,245 ANDs) \textit{Ours} achieves 9.4$\times$ and 4.5$\times$ larger AND reductions (cutting area by 13.6\% and 22.9\% at $+$23.6\% and $+$5.1\% delay vs.\ $+$5.1\% and $-$3.9\% for \textit{DeepSyn}).
On \texttt{i2c}, \texttt{priority}, and \texttt{max}, \textit{DeepSyn} inflates delay by 60.2\%--132.0\% ($\Delta\mathrm{Lev}$ of $+$9 to $+$226), while \textit{Ours} reduces delay on \texttt{i2c} ($-$2.3\% at $-$9.7\% area) and \texttt{max} ($-$2.2\%) and limits delay growth to $+$6.7\% on \texttt{priority}.
Conversely, on \texttt{des\_area} (4,193 ANDs), \textit{Ours} cuts 3.4\% of ANDs ($-$142 vs.\ $-$18), yet dense XOR sharing introduces multi-fanout cut boundaries that raise balanced ASAP7 area by 14.8\%.

\begin{table*}[t]
\centering
\caption{Post-DeepSyn 300-s Refinement Comparison on Frozen 600-s DeepSyn Outputs (Seed 11).}
\label{tab:main_b}
\tcadtableformat
\sisetup{mode=match,reset-text-series=false,retain-explicit-plus=true,table-align-text-before=false}
\setlength{\tabcolsep}{0pt}
\begin{tabular*}{\textwidth}{@{\extracolsep{\fill}} l c S[table-format=+1.2] S[table-format=+2.1] c c S[table-format=+1.2] S[table-format=+1.2] S[table-format=+1.2] S[table-format=+1.2] @{}}
\toprule
& & \multicolumn{4}{c}{AIG Change (vs.\ Frozen Start)} & \multicolumn{2}{c}{ASAP7} & \multicolumn{2}{c}{6-LUT} \\
\cmidrule(lr){3-6}\cmidrule(lr){7-8}\cmidrule(l){9-10}
Method & CPUs & {AND (\%)} & {Med.} & {AND Imp.} & Matched W/T/L & {Area (\%)} & {Delay (\%)} & {LUT (\%)} & {Lev (\%)} \\
\midrule
Conventional & 1 & -0.12 & -1.0 & 24/46 & 41/5/0 & -0.49 & +0.64 & +0.06 & -0.60 \\
Strong-ABC & 1 & -0.32 & -2.5 & 30/46 & 29/6/11 & -0.21 & \bfseries -0.46 & -0.12 & {\underline{\num{-0.97}}} \\
DeepSyn & 1 & -0.36 & 0.0 & 22/46 & 36/5/5 & -0.20 & {\underline{\num{+0.02}}} & -0.14 & \bfseries -1.20 \\
\tcadrowtint{\textwidth}\textbf{Ours} & 1 & -1.20 & {\underline{\num{-21.0}}} & \textbf{41/46} & -- & {\underline{\num{-1.68}}} & +1.40 & \bfseries -0.76 & -0.13 \\
Partition & 64 & -0.23 & -1.5 & 29/46 & 37/6/3 & -0.16 & +0.81 & -0.02 & -0.84 \\
DeepSyn & 64 & {\underline{\num{-1.27}}} & -9.0 & \underline{32/46} & 24/8/14 & -0.41 & +0.46 & -0.27 & +1.14 \\
\tcadrowtint{\textwidth}\textbf{Ours} & 64 & \bfseries -1.50 & \bfseries -28.0 & \textbf{41/46} & -- & \bfseries -2.24 & +0.88 & {\underline{\num{-0.62}}} & +0.25 \\
\bottomrule
\end{tabular*}
\par\vspace{3pt}\noindent
\parbox{\textwidth}{\footnotesize AND Imp.\ counts circuits with strictly fewer ANDs than their own frozen 600-s DeepSyn start; Matched W/T/L reports paired AND wins/ties/losses of \textbf{Ours} at the same CPU count (1-CPU \textbf{Ours} vs.\ 1-CPU baselines; 64-CPU \textbf{Ours} vs.\ 64-CPU baselines, where 64-CPU \textit{DeepSyn} runs a 64-worker parallel portfolio). Bold marks best and underline marks second best per column.}
\end{table*}

\begin{figure}[t]
\centering
\includegraphics{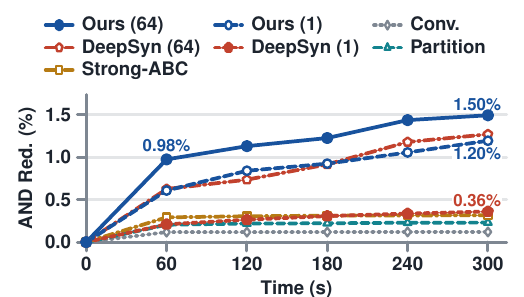}
\caption{Anytime mean relative AND reduction over 300~s starting from frozen 600-s DeepSyn outputs (parent seed 97, refinement seed 11).}
\label{fig:post-deepsyn-convergence}
\end{figure}

\textbf{Post-DeepSyn Refinement and Convergence.}
In Table~\ref{tab:main_b}, 1-CPU \textit{Ours} reduces AND count by 1.20\% (median $-$21.0, improving 41/46 circuits and beating 1-CPU \textit{DeepSyn} on 36/46 with 5 losses vs.\ 0.36\% and 22/46), cuts ASAP7 area by 1.68\%, and achieves the top 6-LUT reduction (0.76\% at $-$0.13\% depth).
At 64 CPUs, \textit{Ours} (1,358 median CPU-s) outperforms both 64-CPU \textit{Partition} (0.23\%) and a 64-CPU \textit{DeepSyn} portfolio (1.27\% across 19,196 median CPU-s, matched W/T/L 24/8/14), reaching 1.50\% AND reduction (0.36\% pooled, median $-$28.0, $\Delta\mathrm{Lev} = -2.54$, improving 41/46 circuits) and a 5.5$\times$ larger balanced ASAP7 area reduction than 64-CPU \textit{DeepSyn} (2.24\% vs.\ 0.41\%; 1.06\% vs.\ 1.08\% area-oriented).
In Fig.~\ref{fig:post-deepsyn-convergence}, 1-CPU \textit{Ours} climbs to 1.20\% (tracking the 64-CPU \textit{DeepSyn} portfolio on one core), while 64-CPU \textit{Ours} reaches 0.98\% by 60~s (already beating 1-CPU \textit{DeepSyn}'s 300-s endpoint on 32/46 circuits) and 1.50\% at 300~s.

\begin{table*}[t]
\centering
\caption{Bitplane Split Search and Subtree Pruning Efficiency.}
\label{tab:e1_pruning}
\tcadtableformat
\sisetup{mode=match,reset-text-series=false,retain-explicit-plus=true,table-align-text-before=false}
\setlength{\tabcolsep}{0pt}
\begin{tabular*}{\textwidth}{@{\extracolsep{\fill}} l r r r @{\hspace{2.5pt}} l r @{\hspace{2.5pt}} l r @{\hspace{2.5pt}} l c r @{}}
\toprule
& \multicolumn{2}{c}{Split Filtering} & \multicolumn{6}{c}{Mean Runtime per Window (ms)} & \multicolumn{2}{c}{Window Quality} \\
\cmidrule(lr){2-3}\cmidrule(lr){4-9}\cmidrule(l){10-11}
\textit{(a) Bitplane Split Search} & {Abort (\%)} & {Repacked} & \multicolumn{2}{c}{Serial} & \multicolumn{2}{c}{Plan} & \multicolumn{2}{c}{Total} & {Acc.} & {Saved ANDs} \\
\midrule
2D Matrix Clustering & -- & -- & 1,200 & (1.00$\times$) & 1,235 & (1.00$\times$) & 1,397 & (1.00$\times$) & 77 & 491 \\
Bitplane Scan (No Abort) & -- & -- & 89 & (13.52$\times$) & 121 & (10.17$\times$) & 282 & (4.96$\times$) & 77 & 499 \\
Bitplane + First-Fit Abort & 10.8 & -- & 78 & (15.38$\times$) & 111 & (11.16$\times$) & 271 & (5.16$\times$) & 77 & 499 \\
\tcadrowtint{\textwidth}\textbf{Bitplane + Rescue (Ours)} & 10.8 & 58,057 & 106 & (11.28$\times$) & 139 & (8.87$\times$) & 299 & (4.68$\times$) & 77 & 499 \\
\bottomrule
\end{tabular*}
\par\vspace{4.5pt}\noindent
\begin{tabular*}{\textwidth}{@{\extracolsep{\fill}} l r S[table-format=2.2] r @{\hspace{2.5pt}} l r @{\hspace{2.5pt}} l c r @{\hspace{2.5pt}} l r @{\hspace{2.5pt}} l @{}}
\toprule
& \multicolumn{2}{c}{Retained Space (Med.)} & \multicolumn{4}{c}{Mean Runtime per Window (ms)} & \multicolumn{5}{c}{Window Quality (vs.\ Ref.)} \\
\cmidrule(lr){2-3}\cmidrule(lr){4-7}\cmidrule(l){8-12}
\textit{(b) Subtree Pruning} & {Nodes} & {\smash{$\log_{10}|\Pi|$}} & \multicolumn{2}{c}{Plan} & \multicolumn{2}{c}{Total} & {Acc.} & \multicolumn{2}{c}{Saved ANDs} & \multicolumn{2}{c@{}}{Match/Beat} \\
\midrule
Unpruned Ref.\ ($K\!=\!2{,}048$) & 7,988.5 & 8.35 & 874 & (1.00$\times$) & 3,794 & (1.00$\times$) & 82 & 538 & (100.0\%) & \multicolumn{2}{c@{}}{--} \\
Unpruned ($K\!=\!256$) & 7,988.5 & 8.35 & 875 & (1.00$\times$) & 1,340 & (2.83$\times$) & 80 & 424 & (78.8\%) & 581/600 & (96.8\%) \\
Pruned, Random Rank & 1,029.5 & 4.61 & 139 & (6.29$\times$) & 409 & (9.28$\times$) & 78 & 439 & (81.6\%) & 576/600 & (96.0\%) \\
Pruned, No Reserve & 421.5 & 4.21 & 128 & (6.81$\times$) & 285 & (13.30$\times$) & 76 & 459 & (85.3\%) & 578/600 & (96.3\%) \\
\tcadrowtint{\textwidth}\textbf{Pruned Default (Ours)} & 445 & 4.59 & 139 & (6.28$\times$) & 299 & (12.68$\times$) & 77 & 499 & (92.8\%) & 580/600 & (96.7\%) \\
\bottomrule
\end{tabular*}
\par\vspace{3pt}\noindent
\parbox{\textwidth}{\footnotesize All times report per-window averages with speedup relative to the top reference row in parentheses. In (a), Abort reports disjoint splits terminated early by the First-Fit state cap (matching unbounded bitplane scan in disjoint candidate identities, state counts, and final ANDs across all 600 windows), and Repacked counts splits improved by rescue repacking (care-density greedy ordering, exact bipartite 2-coloring, or bounded DSATUR backtracking). In (b), $|\Pi|$ counts retained complete plans in the primary search, and Saved ANDs reports total AND reduction over accepted windows with retention relative to the unpruned 2,048-plan reference.}
\end{table*}

\subsection{Resynthesis Engine Analysis}
\label{subsec:exp_engine}

We isolate Section~\ref{sec:single_window_optimization} on a frozen corpus of 600 variable-arity windows ($n \in [6, 16]$) stratified by input arity, output count, and care class from the 9,325 coverage-sampled first-pass windows of the 46 first-saturation circuits (sampled before the wave overlap filter so all 46 benchmarks contribute proportionally): 179 narrow ($6 \le n \le 11$), 371 mid-size ($n = 12$), and 50 wide ($13 \le n \le 16$) windows; 530 (88.3\%) are multi-output ($m \ge 2$, median 6, up to 30) and 451 (75.2\%) carry proved don't-cares (mean 49.1\% DC cells), including 178 (29.7\%) with 1-hop per-output CODCs (149,245 extra masked cells). All variants share identical $\langle F, \mathcal{C}, A_0 \rangle$ inputs and seed 42, passing per-output care verification with zero failures.

\textbf{Bitplane Split Search and Subtree Pruning.}
In Table~\ref{tab:e1_pruning}(a), replacing 2D matrix clustering (1,200~ms serial search, 1,397~ms total, 491 saved ANDs) with unbounded bitplane axis-swap scoring accelerates serial split search by 13.52$\times$ (89~ms) and total window runtime by 4.96$\times$ (282~ms, 499 saved ANDs).
Adding the First-Fit state-limit abort prunes 10.8\% of 15.4 million disjoint splits early, raising serial speedup to 15.38$\times$ (78~ms, 1.14$\times$ over unbounded bitplane scan) and total speedup to 5.16$\times$ (271~ms) with identical disjoint shortlists and final ANDs across all 600 windows.
Rescue repacking tightens state counts on 58,057 splits (0.67\% of 8.68 million checks) and alters disjoint shortlists on 138/600 windows; while net saved ANDs on this corpus remain 499 (77 accepted), it serves as a low-cost interface-width safeguard sustaining an 11.28$\times$ serial speedup (106~ms) and 4.68$\times$ total speedup (299~ms) over 2D matrix clustering.

In Table~\ref{tab:e1_pruning}(b), unpruned planning ($Q=\infty$) leaves a 7,988.5-node median DAG ($10^{8.35}$ plans, 874--875~ms planning).
At a matched $K=256$ cap, default subtree pruning shrinks median DAG size by 18.0$\times$ to 445 nodes ($10^{4.59}$ plans), speeding planning by 6.28$\times$ (139~ms) and total runtime by 4.48$\times$ (299 vs.\ 1,340~ms) while \emph{increasing} saved ANDs from 424 to 499 by concentrating evaluations on higher-evidence branches.
Against an 8$\times$ larger unpruned 2,048-plan reference (3,794~ms, 538 saved ANDs, zero 120-s timeouts), \textit{Pruned Default} runs 12.68$\times$ faster while retaining 92.8\% of saved ANDs (13 wins, 567 ties, and 20 losses across 600 windows, or 13/50/20 across the 83 active windows).
With cofactor alternates kept, randomizing $r_a$ (\textit{Pruned, Random Rank}) drops retention to 81.6\% (439 ANDs, 409~ms over 1,029.5 median nodes), and removing operator reservation (\textit{Pruned, No Reserve}) lowers retention to 85.3\% (459 ANDs).

\begin{figure}[t]
\centering
\includegraphics{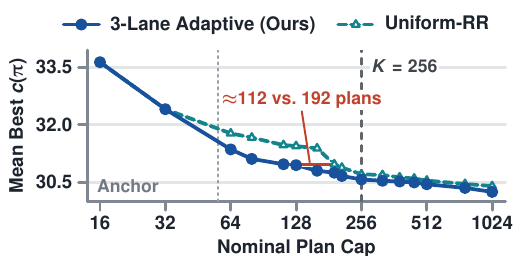}
\caption{Anytime mean best post-probe effective size $c(\pi)$ versus evaluated plans (up to budget $K=1{,}024$, dynamic stopping disabled) across 600 windows.}
\label{fig:budgeted-evaluation}
\end{figure}

\textbf{Budgeted Plan Evaluation.}
In Fig.~\ref{fig:budgeted-evaluation} (dynamic stopping disabled), after the 56-plan anchor, \textit{3-Lane Adaptive} attains smaller mean post-probe sizes $c(\pi)$ than \textit{Uniform-RR} at every checkpoint from 64 to 1,024 plans, matching \textit{Uniform-RR}'s 192-plan $c(\pi)=30.97$ within 112 plans (41.7\% fewer evaluations) and saving more final ANDs at tight budgets (499 vs.\ 477 at $K=64$; 511 vs.\ 507 at $K=256$, agreeing on 592/600 windows).
Across fixed endpoints, savings plateau past $K=208$--$256$ (513 and 511 ANDs vs.\ 514 at $K=512$ and 512 at $K=1{,}024$ at 1.94$\times$ evaluation cost, 373.5 vs.\ 192.5~ms).
Dynamic stopping under $K=256$ stops after 107.1 unique plans on average (median 112), cutting evaluation time by 36.4\% (122.5~ms) and total window time by 18.6\% (304.8~ms) while retaining 499 of 511 saved ANDs (97.7\%).

\textbf{Implementation Design Space and Recovery Funnel.}
\begin{table}[t]
\centering
\caption{Single-Window Engine Leave-One-Out Ablation.}
\label{tab:e3_design_space}
\tcadtableformat
\sisetup{mode=match,reset-text-series=false,retain-explicit-plus=true,table-align-text-before=false}
\setlength{\tabcolsep}{0pt}
\begin{tabular*}{\columnwidth}{@{\extracolsep{\fill}} l r r S[table-format=+2.1] r @{}}
\toprule
Configuration & Acc. & Saved & {$\Delta$ Saved (\%)} & Time (ms) \\
\midrule
\tcadrowtint{\columnwidth}\textbf{Full Engine (Ours)} & 77 & 499 & {--} & 306 \\
\addlinespace[3.0pt]
w/o Decomposition & 63 & 186 & -62.7 & 34 \\
w/o All Care (\smash{$C_j=\mathbb{B}^n$}) & 47 & 237 & -52.5 & 158 \\
w/o Per-Output CODC & 75 & 489 & -2.0 & 248 \\
\addlinespace[3.0pt]
w/o GF(2)/XOR & 73 & 336 & -32.7 & 220 \\
w/o Care Simplification & 66 & 379 & -24.0 & 309 \\
w/o Output-Cone Reuse & 77 & 496 & -0.6 & 302 \\
w/o Shared-Care ISOP & 77 & 500 & +0.2 & 309 \\
w/o Alt. State Encodings & 76 & 460 & -7.8 & 294 \\
\addlinespace[3.0pt]
w/o Final Recovery & 63 & 376 & -24.6 & 264 \\
w/o Long Continuation & 77 & 482 & -3.4 & 294 \\
\bottomrule
\end{tabular*}
\par\vspace{3pt}\noindent
\parbox{\columnwidth}{\footnotesize Acc.\ counts strictly improving windows out of 600; Saved reports total ANDs removed across accepted windows ($\Delta$ Saved relative to Full Engine); Time reports mean runtime per window.}
\end{table}
\begin{table*}[t]
\centering
\caption{Full-Circuit Framework Ablation After Strong-ABC First Saturation Under a 300-s Wall-Clock Budget (64 CPUs, Seed 97).}
\label{tab:e4_framework}
\tcadtableformat
\sisetup{mode=match,reset-text-series=false,retain-explicit-plus=true,table-align-text-before=false}
\setlength{\tabcolsep}{0pt}
\begin{tabular*}{\textwidth}{@{\extracolsep{\fill}} l S[table-format=+1.2] S[table-format=+3.1] S[table-format=+2.1] c S[table-format=+1.2] S[table-format=+1.2] S[table-format=+1.2] S[table-format=+1.2] @{}}
\toprule
& \multicolumn{4}{c}{AIG Change (vs.\ Frozen Start)} & \multicolumn{2}{c}{ASAP7} & \multicolumn{2}{c}{6-LUT} \\
\cmidrule(lr){2-5}\cmidrule(lr){6-7}\cmidrule(l){8-9}
Variant & {AND (\%)} & {Mean $\Delta$} & {Med.} & Ours Wins & {Area (\%)} & {Delay (\%)} & {LUT (\%)} & {Lev (\%)} \\
\midrule
\tcadrowtint{\textwidth}\textbf{Full (Ours)} & \bfseries -6.11 & \bfseries -692.2 & \bfseries -73.5 & -- & -6.29 & +1.73 & -4.55 & +2.20 \\
w/o Care Set (\smash{$C_j=\mathbb{B}^n$}) & -3.90 & -329.8 & -39.0 & 31/46 & -4.63 & +1.49 & -2.28 & +1.33 \\
w/o Pool Enrichment & -3.21 & -340.6 & -36.0 & 38/46 & -4.14 & \bfseries +0.38 & -3.13 & \bfseries -0.42 \\
Random Final Sampling & \bfseries -6.11 & -553.6 & -55.5 & 19/46 & \bfseries -6.69 & +0.62 & \bfseries -4.67 & +0.63 \\
w/o Zero-Gain & -4.79 & -591.3 & -37.5 & 31/46 & -6.58 & +3.08 & -3.05 & +2.52 \\
\bottomrule
\end{tabular*}
\par\vspace{3pt}\noindent
\parbox{\textwidth}{\footnotesize Evaluated across all 46 circuits; \textit{Full (Ours)} reuses the first-saturation row of Table~\ref{tab:main_f}(b). Negative values denote reduction or lower delay; Mean $\Delta$ and Med.\ report mean and median AND node change; Ours Wins counts circuits where \textit{Full (Ours)} achieves strictly fewer ANDs than each ablation. Bold marks the best value per column.}
\end{table*}
\begin{figure*}[t]
\centering
\includegraphics{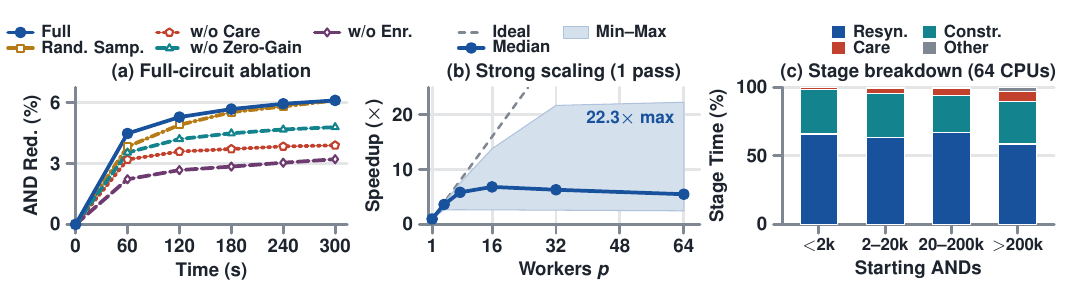}
\caption{Framework ablation and scalability. (a)~Anytime mean relative AND reduction for the Table~\ref{tab:e4_framework} ablations. (b)~Fixed-work single-pass strong scaling across 12 stratified circuits. (c)~Mean single-pass stage breakdown at 64 CPUs across circuit-size tiers (46 active circuits).}
\label{fig:framework-scalability}
\end{figure*}%
In Table~\ref{tab:e3_design_space}, disabling decomposition (\textit{w/o Decomposition}) cuts saved ANDs by 62.7\% (to 186), and removing all don't-cares (\textit{w/o All Care}) drops accepted windows from 77 to 47 and cuts savings by 52.5\% (to 237, while \textit{w/o Per-Output CODC} loses 2.0\% to 489 ANDs).
Under \textit{Full Engine}, 76 of 77 accepted windows and 492 of 499 saved ANDs (98.6\%) come from multi-output windows ($m \ge 2$).
Disabling parity synthesis (\textit{w/o GF(2)/XOR}), final recovery (\textit{w/o Final Recovery}), and bitplane MFFC simplification (\textit{w/o Care Simplification}) reduces saved ANDs by 32.7\%, 24.6\%, and 24.0\%, respectively; \textit{w/o Alt.\ State Encodings} and \textit{w/o Long Continuation} contribute 7.8\% and 3.4\%, while output-cone reuse adds 0.6\% and \textit{w/o Shared-Care ISOP} shows a 1-AND interaction under care simplification.

\subsection{Framework Ablation and Scaling}
\label{subsec:exp_framework}

\textbf{Full-Circuit Framework Ablations.}
Table~\ref{tab:e4_framework} and Fig.~\ref{fig:framework-scalability}(a) ablate Section~\ref{sec:large_window_resynthesis} across all 46 first-saturation circuits (300~s, 64 CPUs, seed 97), where disabling an outer stage permits additional passes:
\begin{itemize}
\item \textbf{Care-Set Extraction:} Setting $C_j = \mathbb{B}^n$ (\textit{w/o Care Set}) cuts Pass-1 savings by 2.08$\times$ (4,795 to 2,307 ANDs, 672 to 442 applied) and lowers 300-s reductions to 3.90\% ANDs ($-$329.8 vs.\ $-$692.2 mean ANDs; 3.48\% area-oriented ASAP7) and 2.28\% 6-LUTs (\textit{Full} wins 31/46).
\item \textbf{Pool Enrichment:} Disabling widening, sidetracks, cone absorption, and joint expansion (\textit{w/o Pool Enrichment}) cuts Pass-1 savings by 42.3\% (to 2,767 ANDs) and plateaus after 120~s at 3.21\% AND, 4.14\% ASAP7 area, and 3.13\% 6-LUT reductions (\textit{Full} wins 38/46).
\item \textbf{Coverage-Aware Sampling:} Uniform random draws (\textit{Random Final Sampling}) raise Pass-1 median node overlap by 6.8$\times$ (278 to 1,888), cut unique coverage by 34.2\%, double conflict rejects (3.8\% to 8.3\%), and drop Pass-1 applied windows from 672 to 385 (1,788 ANDs). Fast resampling over 300~s catches up on small graphs ($<$20k ANDs) to tie at 6.11\% equal-weighted ANDs, yet \textit{Full} leads at 60~s (4.48\% vs.\ 3.83\%), lifts 300-s reduction on the 12 large circuits ($\ge$20k ANDs) from 3.48\% to 4.79\% (21,700 vs.\ 15,132 saved ANDs, e.g., 10.51\% vs.\ 5.93\% on \texttt{des\_perf} and 40.60\% vs.\ 29.27\% on \texttt{mem\_ctrl}), and boosts 46-circuit mean and median node savings by 25.0\% and 32.4\%.
\item \textbf{Zero-Gain Replacement:} Positive-gain-only cycles (\textit{w/o Zero-Gain}) match Pass~1 (4,795 ANDs) yet trail by 60~s (3.54\% vs.\ 4.48\%) and end at 4.79\% ANDs (\textit{Full} wins 31/46); balanced ASAP7 reaches $-$6.58\% area at $+$3.08\% delay ($\Delta\mathrm{Lev} = +1.24$ vs.\ $-0.61$), while \textit{Full} improves area-oriented ASAP7 ($-$5.38\% vs.\ $-$4.48\%) and 6-LUT reduction (4.55\% vs.\ 3.05\%).
\end{itemize}

\textbf{Parallel Strong Scaling.}
Across 12 stratified circuits (901 to 796,555 ANDs, single 128-window pass, seed 97), $p \in \{1, 4, 8, 16, 32, 64\}$ workers produce identical output AIGs.
In Fig.~\ref{fig:framework-scalability}(b), median wall speedup rises from 3.64$\times$ at $p=4$ and 5.85$\times$ at $p=8$ to 6.84$\times$ at $p=16$ (mean 7.29$\times$ at $p=16$ and 7.42$\times$ at $p=64$; median resynthesis-batch speedup 7.89$\times$ at $p=64$).
Sub-second multi-wave tails bound small-circuit speedup at $p=32$--$64$ (6.32$\times$ and 5.51$\times$), while \texttt{des\_perf} scales to 21.71$\times$ and 22.29$\times$ (37.35$\times$ batch, and 41.35$\times$ on \texttt{leon3} under adaptive budgeting).

\textbf{Per-Stage Runtime Breakdown and Telemetry.}
In Fig.~\ref{fig:framework-scalability}(c), Pass~1 at 64 CPUs across all 46 first-saturation circuits constructs 74,128 candidates, samples 9,325, admits 4,104 past the wave overlap filter to resynthesis calls, accepts 685, and applies 672 (98.1\%, 10 conflict and 3 cycle rejections, 4,795 saved ANDs).
Across $<$2k (16 circuits, median 2.01~s), 2k--20k (18, 6.92~s), 20k--200k (8, 6.69~s), and $>$200k (4, 7.90~s) tiers, sample-first shortlisting keeps window construction at 27.1\%--32.6\% even above 200k ANDs, leaving parallel resynthesis at 58.7\%--67.2\%, sampling plus replacement at 0.06\%--3.17\%, and care extraction at 3.5\% mean time (52.3\% proved-excluded shared rows, 37.6\% witnessed rows, and 10.1\% conservatively retained rows).

\section{Conclusion}
\label{sec:conclusion}

This paper presented a budgeted, care-aware multi-output AIG resynthesis framework that continues shrinking circuits and mapped netlists after strong standard AIG optimization saturates. At the circuit level, a sample-first, multi-wave workflow constructs variable-arity windows via calibrated widening and shared-support bundle growth, extracts sound bounded-cone controllability and one-hop per-output observability don't-cares, and applies conflict-free positive- and zero-gain replacements with cycle and optional level-guard backfill. Inside each window, our resynthesis engine combines bitplane beam search and rescue coloring (11.28$\times$ faster serial split search) with shared-DAG subtree pruning (4.48$\times$ faster than matched-budget unpruned evaluation while saving more ANDs), dynamic-stopping plan evaluation, parity co-synthesis, and care-masked simplification. Across 46 benchmarks under a 300-s budget, the framework reduces AND count by 4.76\% on 1 CPU (5.59\% ASAP7 area) and 6.11\% on 64 CPUs (6.29\% area) after Strong-ABC saturation while reducing mean AIG depth, and still removes 1.20\%--1.50\% of ANDs and 1.68\%--2.24\% of area after 600~s of deep hybrid synthesis. Future work will extend conflict-guarded observability beyond immediate fanouts and couple window scoring directly to physical area and delay models.

\section*{Acknowledgment}
The authors used OpenAI ChatGPT/Codex and Google Gemini to assist with code and figure-script development (Sections~\ref{sec:large_window_resynthesis}--\ref{sec:experimental_results}) and manuscript drafting and editing (Sections~\ref{sec:introduction}--\ref{sec:conclusion}). All code, experimental data, and text were verified by the authors, who take full responsibility for this work.

\bibliographystyle{IEEEtran}
\bibliography{references}

\begin{thebibliography}{10}
\providecommand{\url}[1]{#1}
\csname url@samestyle\endcsname
\providecommand{\newblock}{\relax}
\providecommand{\bibinfo}[2]{#2}
\providecommand{\BIBentrySTDinterwordspacing}{\spaceskip=0pt\relax}
\providecommand{\BIBentryALTinterwordstretchfactor}{4}
\providecommand{\BIBentryALTinterwordspacing}{\spaceskip=\fontdimen2\font plus
\BIBentryALTinterwordstretchfactor\fontdimen3\font minus
  \fontdimen4\font\relax}
\providecommand{\BIBforeignlanguage}[2]{{%
\expandafter\ifx\csname l@#1\endcsname\relax
\typeout{** WARNING: IEEEtran.bst: No hyphenation pattern has been}%
\typeout{** loaded for the language `#1'. Using the pattern for}%
\typeout{** the default language instead.}%
\else
\language=\csname l@#1\endcsname
\fi
#2}}
\providecommand{\BIBdecl}{\relax}
\BIBdecl

\bibitem{brayton2010abc}
R.~Brayton and A.~Mishchenko, ``{ABC}: An academic industrial-strength
  verification tool,'' in \emph{Proc. Int. Conf. Comput. Aided Verification
  (CAV)}, vol. 6174, 2010, pp. 24--40.

\bibitem{mishchenko2006dag}
A.~Mishchenko, S.~Chatterjee, and R.~Brayton, ``{DAG}-aware {AIG} rewriting: A
  fresh look at combinational logic synthesis,'' in \emph{Proc. ACM/IEEE Design
  Autom. Conf. (DAC)}, 2006, pp. 532--535.

\bibitem{lee2022simulation}
S.-Y. Lee, H.~Riener, A.~Mishchenko, R.~K. Brayton, and G.~De~Micheli, ``A
  simulation-guided paradigm for logic synthesis and verification,'' \emph{IEEE
  Trans. Comput.-Aided Des. Integr. Circuits Syst.}, vol.~41, no.~8, pp.
  2573--2586, Aug. 2022.

\bibitem{haaswijk2020exact}
W.~Haaswijk, M.~Soeken, A.~Mishchenko, and G.~De~Micheli, ``{SAT}-based exact
  synthesis: Encodings, topology families, and parallelism,'' \emph{IEEE Trans.
  Comput.-Aided Des. Integr. Circuits Syst.}, vol.~39, no.~4, pp. 871--884,
  Apr. 2020.

\bibitem{reichl2023qbf}
F.-X. Reichl, F.~Slivovsky, and S.~Szeider, ``Circuit minimization with
  {QBF}-based exact synthesis,'' in \emph{Proc. AAAI Conf. Artif. Intell.
  (AAAI)}, vol.~37, 2023, pp. 4087--4094.

\bibitem{reichl2024eslim}
------, ``{eSLIM}: Circuit minimization with {SAT} based local improvement,''
  in \emph{Proc. Int. Conf. Theory Appl. Satisfiability Testing (SAT)}, vol.
  305, 2024, pp. 23:1--23:14.

\bibitem{mishchenko2005cdc}
A.~Mishchenko and R.~K. Brayton, ``{SAT}-based complete don't-care computation
  for network optimization,'' in \emph{Proc. Design, Autom. Test Eur. Conf.
  Exhib. (DATE)}, 2005, pp. 412--417.

\bibitem{riener2022window}
H.~Riener, S.-Y. Lee, A.~Mishchenko, and G.~De~Micheli, ``{Boolean} rewriting
  strikes back: Reconvergence-driven windowing meets resynthesis,'' in
  \emph{Proc. Asia South Pacific Design Autom. Conf. (ASP-DAC)}, 2022, pp.
  395--402.

\bibitem{zhu2023mffw}
X.~Zhu, R.~Tang, L.~Chen, X.~Li, X.~Huang, M.~Yuan, W.~Sheng, and J.~Xu, ``A
  database dependent framework for {K}-input maximum fanout-free window
  rewriting,'' in \emph{Proc. ACM/IEEE Design Autom. Conf. (DAC)}, 2023, pp.
  1--6.

\bibitem{tang2025mffw}
R.~Tang, X.~Zhu, L.~Chen, X.~Li, X.~Huang, M.~Yuan, and J.~Xu, ``Maximum
  fanout-free window enumeration: Towards multi-output sub-structure
  synthesis,'' in \emph{Proc. Design, Autom. Test Eur. Conf. Exhib. (DATE)},
  2025, pp. 1--7.

\bibitem{chen2025rewiring}
J.-H. Chen, J.-H.~R. Jiang, and A.~Mishchenko, ``Versatile rewiring and
  concurrent resynthesis for high-quality customized optimization,'' in
  \emph{Proc. IEEE/ACM Int. Conf. Comput.-Aided Des. (ICCAD)}, 2025, pp. 1--9.

\bibitem{tempiacalvino2026shared}
A.~Tempia~Calvino, A.~Xess, A.~Prasad, J.~Minz, E.~Testa, W.~Lau~Neto,
  A.~Mishchenko, G.~De~Micheli, P.~Vuillod, and L.~Amaru, ``Shared logic
  unleashed: Multiple-node {Boolean} optimization for next-gen synthesis,'' in
  \emph{Proc. ACM/IEEE Design Autom. Conf. (DAC)}, 2026, pp. 1--7.

\bibitem{martinello2010klcuts}
O.~Martinello, Jr., F.~S. Marques, R.~P. Ribas, and A.~I. Reis, ``{KL}-cuts: A
  new approach for logic synthesis targeting multiple output blocks,'' in
  \emph{Proc. Design, Autom. Test Eur. Conf. Exhib. (DATE)}, 2010, pp.
  777--782.

\bibitem{machado2017decomposition}
L.~Machado and J.~Cortadella, ``{Boolean} decomposition for {AIG}
  optimization,'' in \emph{Proc. ACM Great Lakes Symp. VLSI (GLSVLSI)}, 2017,
  pp. 143--148.

\bibitem{tangEDGEDBMSEmpoweredBoolean2025}
R.~Tang, X.~Zhu, X.~Zhang, L.~Chen, X.~Li, M.~Yuan, and J.~Xu, ``{EDGE}:
  {DBMS}-empowered {Boolean} decomposition for {GIG} synthesis,'' in
  \emph{Proc. ACM/IEEE Design Autom. Conf. (DAC)}, 2025, pp. 1--7.

\bibitem{tangMultiOutputBooleanDecomposition2026}
R.~Tang, Y.~Wang, X.~Li, L.~Chen, M.~Yuan, M.~Wong, and J.~Xu, ``Multi-output
  {Boolean} decomposition via compatible vector clustering,'' in \emph{Proc.
  IEEE/ACM Int. Conf. Comput.-Aided Des. (ICCAD)}, 2026.

\bibitem{mishchenko2006flexibilities}
A.~Mishchenko, J.~S. Zhang, S.~Sinha, J.~R. Burch, R.~K. Brayton, and
  M.~Chrzanowska-Jeske, ``Using simulation and satisfiability to compute
  flexibilities in {Boolean} networks,'' \emph{IEEE Trans. Comput.-Aided Des.
  Integr. Circuits Syst.}, vol.~25, no.~5, pp. 743--755, May 2006.

\bibitem{curtis1962switching}
H.~A. Curtis, \emph{A New Approach to the Design of Switching Circuits}.\hskip
  1em plus 0.5em minus 0.4em\relax Princeton, NJ, USA: Van Nostrand, 1962.

\bibitem{bertacco1997disjunctive}
V.~Bertacco and M.~Damiani, ``The disjunctive decomposition of logic
  functions,'' in \emph{Proc. IEEE/ACM Int. Conf. Comput.-Aided Des. (ICCAD)},
  1997, pp. 78--82.

\bibitem{wan1992decomposition}
W.~Wan and M.~A. Perkowski, ``A new approach to the decomposition of
  incompletely specified multi-output functions based on graph coloring and
  local transformations and its application to {FPGA} mapping,'' in \emph{Proc.
  Eur. Design Autom. Conf. (EURO-DAC)}, 1992, pp. 230--235.

\bibitem{wurth1995multiple}
B.~Wurth, K.~Eckl, and K.~Antreich, ``Functional multiple-output decomposition:
  Theory and an implicit algorithm,'' in \emph{Proc. ACM/IEEE Design Autom.
  Conf. (DAC)}, 1995, pp. 54--59.

\bibitem{lai1996obdd}
Y.-T. Lai, K.-R.~R. Pan, and M.~Pedram, ``{OBDD}-based function decomposition:
  Algorithms and implementation,'' \emph{IEEE Trans. Comput.-Aided Des. Integr.
  Circuits Syst.}, vol.~15, no.~8, pp. 977--990, Aug. 1996.

\bibitem{lin2008ashenhurst}
H.-P. Lin, J.-H.~R. Jiang, and R.-R. Lee, ``To {SAT} or not to {SAT}:
  {Ashenhurst} decomposition in a large scale,'' in \emph{Proc. IEEE/ACM Int.
  Conf. Comput.-Aided Des. (ICCAD)}, 2008, pp. 32--37.

\bibitem{lee2008bidecomp}
R.-R. Lee, J.-H.~R. Jiang, and W.-L. Hung, ``Bi-decomposing large {Boolean}
  functions via interpolation and satisfiability solving,'' in \emph{Proc.
  ACM/IEEE Design Autom. Conf. (DAC)}, 2008, pp. 636--641.

\bibitem{tempiacalvino2025acd}
A.~Tempia~Calvino, G.~De~Micheli, A.~Mishchenko, and R.~Brayton, ``Enhancing
  delay-driven {LUT} mapping with {Boolean} decomposition,'' \emph{IEEE Trans.
  Comput.-Aided Des. Integr. Circuits Syst.}, vol.~44, no.~3, pp. 1017--1030,
  Mar. 2025.

\bibitem{mishchenko2001bidecomposition}
A.~Mishchenko, B.~Steinbach, and M.~Perkowski, ``An algorithm for
  bi-decomposition of logic functions,'' in \emph{Proc. ACM/IEEE Design Autom.
  Conf. (DAC)}, 2001, pp. 103--108.

\bibitem{lee2023peephole}
S.-Y. Lee and G.~De~Micheli, ``Heuristic logic resynthesis algorithms at the
  core of peephole optimization,'' \emph{IEEE Trans. Comput.-Aided Des. Integr.
  Circuits Syst.}, vol.~42, no.~11, pp. 3958--3971, Nov. 2023.

\bibitem{liu2023rethinking}
T.~Liu and E.~F.~Y. Young, ``Rethinking {AIG} resynthesis in parallel,'' in
  \emph{Proc. ACM/IEEE Design Autom. Conf. (DAC)}, 2023, pp. 1--6.

\bibitem{sun2024parallel}
Y.~Sun, T.~Liu, M.~D.~F. Wong, and E.~F.~Y. Young, ``Massively parallel {AIG}
  resubstitution,'' in \emph{Proc. ACM/IEEE Design Autom. Conf. (DAC)}, 2024,
  pp. 1--6.

\bibitem{riener2019onthefly}
H.~Riener, W.~Haaswijk, A.~Mishchenko, G.~De~Micheli, and M.~Soeken,
  ``On-the-fly and {DAG}-aware: Rewriting {Boolean} networks with exact
  synthesis,'' in \emph{Proc. Design, Autom. Test Eur. Conf. Exhib. (DATE)},
  2019, pp. 1649--1654.

\bibitem{riener2020exact}
H.~Riener, A.~Mishchenko, and M.~Soeken, ``Exact {DAG}-aware rewriting,'' in
  \emph{Proc. Design, Autom. Test Eur. Conf. Exhib. (DATE)}, 2020, pp.
  732--737.

\bibitem{yang2012lazyman}
W.~Yang, L.~Wang, and A.~Mishchenko, ``Lazy man's logic synthesis,'' in
  \emph{Proc. IEEE/ACM Int. Conf. Comput.-Aided Des. (ICCAD)}, 2012, pp.
  597--604.

\bibitem{amaru2015epfl}
\BIBentryALTinterwordspacing
L.~Amar{\'u}, P.-E. Gaillardon, and G.~De~Micheli, ``The {EPFL} combinational
  benchmark suite,'' in \emph{Proc. Int. Workshop Logic Synth. (IWLS)}, 2015.
  [Online]. Available: \url{https://github.com/lsils/benchmarks}
\BIBentrySTDinterwordspacing

\bibitem{albrecht2005iwls}
\BIBentryALTinterwordspacing
C.~Albrecht, ``{IWLS} 2005 benchmarks,'' in \emph{Proc. Int. Workshop Logic
  Synth. (IWLS)}, 2005. [Online]. Available:
  \url{https://www.iwls.org/iwls2005/benchmarks.html}
\BIBentrySTDinterwordspacing

\bibitem{chatterjee2006bias}
S.~Chatterjee, A.~Mishchenko, R.~K. Brayton, X.~Wang, and T.~Kam, ``Reducing
  structural bias in technology mapping,'' \emph{IEEE Trans. Comput.-Aided Des.
  Integr. Circuits Syst.}, vol.~25, no.~12, pp. 2894--2903, Dec. 2006.

\bibitem{clark2016asap7}
L.~T. Clark, V.~Vashishtha, L.~Shifren, A.~Gujja, S.~Sinha, B.~Cline,
  C.~Ramamurthy, and G.~Yeric, ``{ASAP7}: A 7-nm {finFET} predictive process
  design kit,'' \emph{Microelectron. J.}, vol.~53, pp. 105--115, Jul. 2016.

\bibitem{mishchenko2007priority}
A.~Mishchenko, S.~Cho, S.~Chatterjee, and R.~K. Brayton, ``Combinational and
  sequential mapping with priority cuts,'' in \emph{Proc. IEEE/ACM Int. Conf.
  Comput.-Aided Des. (ICCAD)}, 2007, pp. 354--361.

\bibitem{mishchenko2007lut}
A.~Mishchenko, S.~Chatterjee, and R.~K. Brayton, ``Improvements to technology
  mapping for {LUT}-based {FPGAs},'' \emph{IEEE Trans. Comput.-Aided Des.
  Integr. Circuits Syst.}, vol.~26, no.~2, pp. 240--253, Feb. 2007.

\end{thebibliography}

\end{document}